\documentclass[5p,times,twocolumn]{elsarticle}

\usepackage{graphicx}
\usepackage{amsfonts}
\usepackage{amssymb}
\usepackage{amsmath}
\usepackage{amsthm}
\usepackage{enumitem}
\usepackage{booktabs}
\usepackage{tabularx}
\usepackage{capt-of}
\usepackage[T1]{fontenc}
\usepackage{xcolor}
\usepackage{placeins}
\usepackage{microtype}

\graphicspath{{./}{figures/}{figs/}{figs/figures/}}

\journal{Measurement}
\biboptions{numbers,sort&compress}

\begin{document}

\begin{frontmatter}

\title{Physics-Informed Adaptive Weighted Reconstruction for Drift Error Correction of Magnetic-Array Current Sensors}

\renewcommand{\ttdefault}{pcr}

\author[ysu]{Keyu Hou}
\ead{keyuhou@stumail.ysu.edu.cn}

\author[ysu]{Zhengwei Qu\corref{corresponding}}
\ead{ysu_qzw@163.com}

\author[thu]{Xiaohu Liu}
\ead{cquliuxiaohu@tsinghua.edu.cn}

\author[thu]{Shisong Li\corref{corresponding}}
\ead{shisongli@tsinghua.edu.cn}

\address[ysu]{School of Electrical Engineering, Yanshan University,
	Qinhuangdao 066000, Hebei, China}
\address[thu]{Department of Electrical Engineering, Tsinghua University,
	Beijing 100084, China}

\cortext[corresponding]{Corresponding authors.}

\begin{abstract}
Concurrent drift in multiple sensing channels reduces the accuracy of magnetic-array current sensors. This paper presents a physics-informed adaptive weighted reconstruction (PIAWR) method that recovers affected channel outputs from healthy measurements. A combinatorial search based on principal component analysis and squared prediction error identifies drifted channels. Local reconstruction combines calibration-based regularization with Huber weighting. The regularization parameter is selected offline using healthy data and synthetic drift, so correction requires no reference current sensor during operation. Experiments on an eight-element tunnel magnetoresistance array cover two-, three- and five-channel drift. PIAWR reduces the current root-mean-square error from 20.6 to 11.2\,mA under two-channel drift and from 68.6 to 6.50\,mA under five-channel drift, with three healthy channels remaining. Ablation shows that calibration regularization provides most of the improvement, while Huber weighting further reduces the error by 1--3\% when a reference channel is contaminated at the selected regularization strength. For drift developing during measurement, the error decreases from 54.99 to 13.44\,mA, comparable to Kalman self-calibration. In a staged test using fundamental waveforms synthesized from measured amplitudes and phases with added Gaussian noise, replacing identified channels reduces the fused-current root-mean-square phase error relative to the reference current from 2.00$^\circ$ to 0.022$^\circ$. The reconstructed current retains the phase reference provided by the healthy channels.
\end{abstract}


\end{frontmatter}
\raggedbottom

\section{Introduction}

The large-scale integration of renewable generation and
high-voltage direct current (HVDC) transmission has reshaped
the dynamic behavior of modern power systems, introducing
strong stochasticity together with broadband current
components~\cite{LiLicheng2022,Li2024Review}. Accurate
measurement under such conditions---where DC
content, high-order harmonics, and electromagnetic
interference coexist---is difficult but essential for
transparent power
grid~\cite{SunHongyu2024}. Conventional
magnetic-core current sensors are constrained in this regime
by their limited bandwidth, susceptibility to magnetic
saturation, and bulky
structure~\cite{Ripka2010Review}.

Magnetic-array current sensors (MACS), which arrange multiple
high-sensitivity tunnel magnetoresistance (TMR) elements
around the conductor under test, offer an attractive
alternative. By inverting the spatially distributed
magnetic-field samples through an array algorithm, the
target current can be reconstructed without enclosing the
conductor in a magnetic
core~\cite{yu2018,Bazzocchi2000Interference}. Recent works
have explored this idea in several directions: rectangular
topologies for busbar
applications~\cite{Guo2018RectangularMS,Zhu2025TIM},
non-invasive three-phase cable measurement with crosstalk
analysis~\cite{Luo2025threecable}, interference-suppression
techniques tailored to power converters~\cite{chen2023postion},
and self-powered monitoring systems integrating energy
harvesting and wireless
communication~\cite{An2025SelfPowered}. Comprehensive reviews
have surveyed the rapid progress of magnetoresistive current
sensing along the materials, optimization, and application
axes~\cite{Yang2024Prospective,Bian2024TMRReview}.
Improvements in TMR chip integration---low-noise interface
circuits and optimized flux concentrators in
particular---have further enhanced sensitivity and
electromagnetic immunity. Despite this progress, long-term
stability remains a recognized obstacle to the practical
deployment of MACS in field
installations~\cite{liu2026}.

The accuracy of an individual TMR element is affected by
several degradation mechanisms acting on different time
scales. Cyclic temperature variations induce
thermo-mechanical stress within the chip package, leading
to irreversible sensitivity loss and zero-point
drift~\cite{Kuai2024Temperature,Wu2024FPGA,Tian2024IPOADBN}.
Spatial electromagnetic crosstalk from adjacent
conductors~\cite{Luo2025threecable} and geometric
deformation caused by thermal expansion or electromagnetic
forces~\cite{chen2023postion} alter the magnetic-field
transfer characteristics in a less predictable manner.
Process-induced variations during semiconductor
manufacturing also produce non-uniform aging rates across
sensing elements. When these individual-channel drifts propagate
through the array inversion process, the overall
current-estimation accuracy can degrade considerably.
Drift monitoring and self-correction are thus
essential for ensuring the long-term reliability of MACS.

Data-driven methods exploit the latent cross-channel
correlations of an array and provide a hardware-free route
to sensor condition evaluation. Within this family, principal
component analysis (PCA) and the associated squared
prediction error (SPE) statistic have a long history in
process monitoring~\cite{chen2025,Yu2023Challenges} and have
been adopted for measurement-error assessment of grid
instruments such as capacitive voltage
transformers~\cite{Zhang2017Monitoring}. The reconstruction
framework introduced by Dunia and Qin~\cite{dunia1998}
formalized how a faulty variable can be recovered from the
remaining healthy ones by minimizing the residual in the
PCA subspace; it was later refined into reconstruction-based
fault identification and contribution
analysis~\cite{Yue2001RBC,Alcala2009RBC}. For MACS
specifically, PCA-based models have been used to identify
abnormal sensing channels~\cite{Liu2024selfhealting}. More
recent efforts have explored complementary directions,
including neural-network-based eccentricity correction in
TMR arrays~\cite{Li2025Adaptive,Tang2025GWOBP} and
parametric-equalization for wideband current
measurement~\cite{Niu2024Wideband}.

Two limitations, however, remain when these tools are
transferred to practical drift-correction problems. The
first concerns the well-known smearing
effect~\cite{Westerhuis2000Generalized,VandenKerkhof2013Smearing}:
when more than one channel drifts simultaneously, the
abnormal observations contaminate the residual structure
and spread the reconstruction error across channels.
Restricting the reconstruction basis to a locally identified
healthy subset alleviates this contamination, but the purely
statistical basis weakens as the number of healthy channels
decreases, which is precisely the regime in which a
correction is most needed. The second concerns the prior
information that is available but not used. Each MACS
channel is individually calibrated against a known current
reference; this calibration relation provides a physically
grounded estimate of how a healthy channel should respond,
yet conventional residual-minimization reconstructions
discard it.

Several alternatives have been considered for related
problems. Kalman-filter-based self-correction is widely used
in instrumentation but typically requires an explicit
state-space model of the drift dynamics, which is difficult
to obtain for the heterogeneous mechanisms summarized
above. Robust PCA~\cite{Candes2011RPCA} can separate sparse
anomalies from a low-rank background, but its batch nature
and parameter sensitivity limit its use in MACS
correction. Deep-learning-based anomaly reconstruction has
also been proposed for sensor-fault scenarios, but it often
requires larger fault datasets and offers limited
interpretability, which is not ideal for the small-sample,
calibration-driven setting of MACS
deployment~\cite{Yu2023Challenges}. For the MACS problem
considered here, the correction method should retain the
simplicity of the PCA--SPE formulation but should not rely
entirely on healthy-channel redundancy.

Physics-informed machine
learning~\cite{Raissi2019PINN,Karniadakis2021Review}
offers a useful way to handle this imbalance. A physical
model can be introduced as a soft constraint when the
data-driven term is weakly constrained, so that the
solution is not determined only by a small and possibly
noisy set of healthy channels.
The MACS calibration relation is precisely such a model.
Combined with an adaptive weighting rule motivated by
M-estimation
theory~\cite{Huber1964,HuberRonchetti2009}, this prior can
be used to stabilize the reconstruction even when only a
small number of healthy channels remain.

Here we develop a physics-informed adaptive weighted
reconstruction (PIAWR) method along these lines. PCA
residual consistency is retained as the data-fidelity term
and supplemented by a calibration-based regularization term
that anchors the solution to a physically inferred
reference value. A residual-driven Huber weighting scheme
down-weights normal channels whose instantaneous behavior
appears unreliable. To avoid relying on a reference current
sensor during correction, the regularization parameter is
fixed in advance through an offline procedure that uses
only healthy training data with synthetic drift injection.
We evaluate the method on an eight-element circular MACS prototype under three progressively degraded conditions: a mild two-channel drift, an intermediate three-channel concurrent drift, and a demanding five-channel case in which only three healthy channels remain. Controlled changes in the signal-conditioning circuits produce representative channel-response errors; these tests do not reproduce every long-term aging mechanism of TMR elements.

Compared with previous studies on MACS drift correction, the present work moves beyond drift identification and purely statistical reconstruction. It
incorporates the calibration model as a soft regularization term, introduces
residual-driven Huber weighting in the local reconstruction, and evaluates the
method under reduced healthy-channel redundancy. Additional identification-boundary,
ablation, and baseline analyses specify the conditions under which these
components are useful and the conditions in which correction can fail.

The main contributions of this paper are summarized as
follows:

\begin{enumerate}[label=(\arabic*), leftmargin=*, nosep, itemsep=1ex]
\item A unified physics-informed drift-reconstruction
framework is established for MACS. PCA residual
minimization and calibration-based regularization are
combined in a single optimization form that admits both a
vector interpretation and a scalar channel-wise
implementation.

\item A residual-driven adaptive weighting mechanism, built
on Huber M-estimation, is incorporated into the local
reconstruction step. The mechanism adjusts the relative contributions of
nominally healthy channels according to residual consistency and protects
the reconstruction when a reference channel is contaminated, for example
by a missed detection or a transient fault. Ablation and contamination
tests show that this protection is strongest when the physical prior is
weak or unavailable.

\item A reference-sensor-free procedure is built by
combining combinatorial drift identification, local-subset
reconstruction, and offline calibration of the
regularization parameter. Experiments on an eight-element
prototype show where PIAWR is most helpful: when the
identified healthy subset becomes small and the purely
statistical reconstruction is poorly supported.
\end{enumerate}

\section{Methodology}
\label{sec:method}

\subsection{Problem formulation and drift identification}
\label{sec:problem_formulation}

\begin{figure}[htbp]
\centering
\includegraphics[width=\columnwidth]{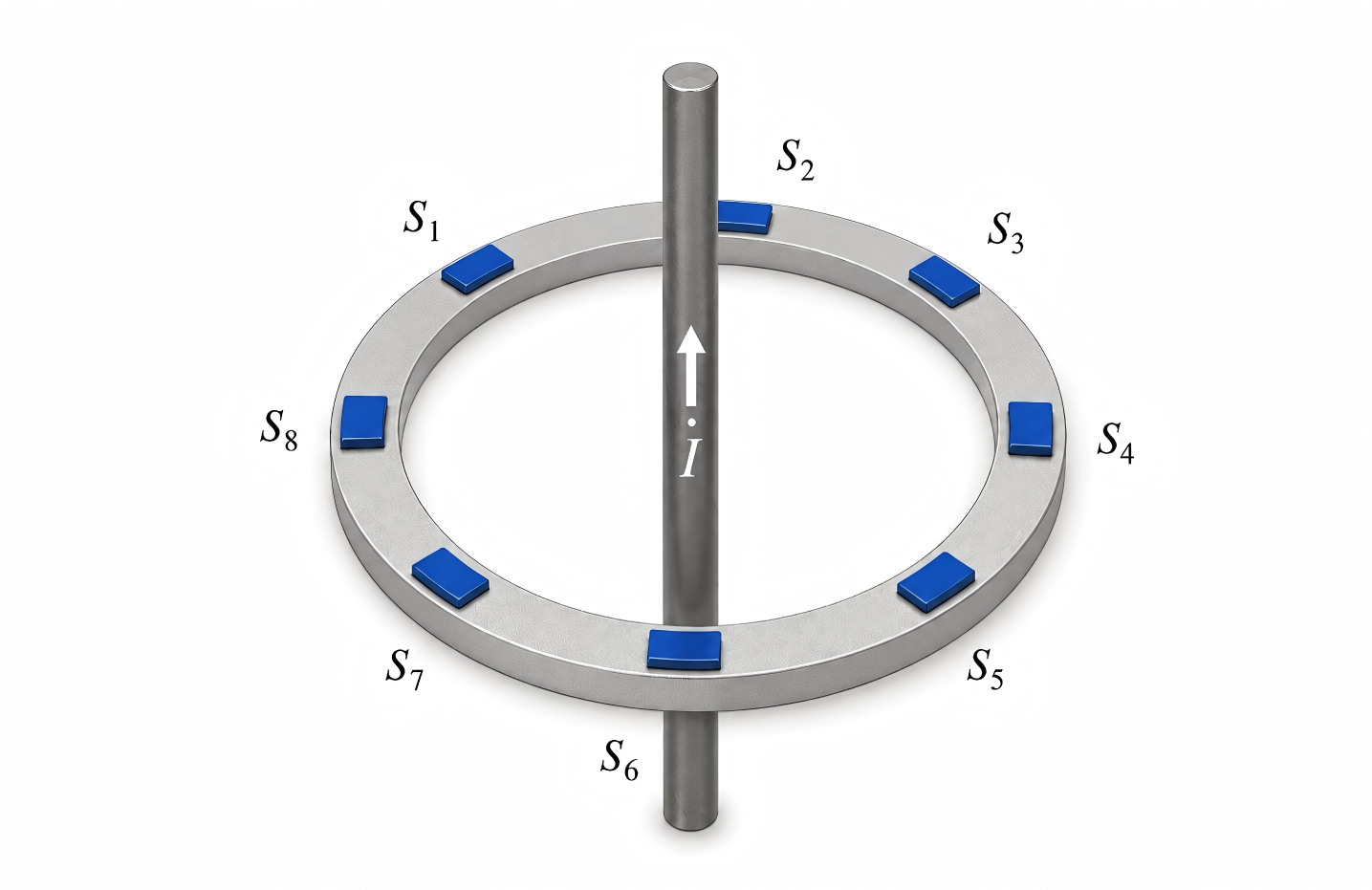}
\caption{Schematic of current measurement using the circular-array MACS.}
\label{fig:current_measurement_schematic}
\end{figure}

As illustrated in Fig.~\ref{fig:current_measurement_schematic}, the magnetic-array current sensor (MACS) adopts a circular array topology in which each TMR sensing unit is tangentially oriented to measure the local magnetic flux density generated by the conductor current. In this work, the drift-correction problem is formulated in the calibrated voltage domain rather than through direct magnetic-field inversion.

In practice, each TMR element converts magnetic flux density into a voltage signal. The output voltage of the $k$-th sensing channel is related to the measured current through a linear calibration model:
\begin{equation}
u_k(t)=\xi_k\,i(t)+b_k
\label{eq:voltage_current}
\end{equation}
where $\xi_k$ is the current-to-voltage calibration coefficient and $b_k$ is the DC offset. Accordingly, the following analysis is formulated in the calibrated voltage domain; after channel-wise calibration, each voltage output provides an equivalent current estimate, and correcting the drifted voltage output directly improves the final current reconstruction.

Equation~\eqref{eq:voltage_current} is a time-domain calibration relation over the tested operating conditions, not a frequency-dependent transfer-function model. PIAWR reconstructs data; it does not correct drift parameters. The samples of a channel identified as drifted are replaced by values computed from the healthy channels, and the gain, offset and phase response of the drifted sensor are not estimated. At the fundamental, a phase shift $\delta$ in a drifted channel changes its calibrated output by a component of relative magnitude $2|\sin(\delta/2)|\approx|\delta|$, nearly in quadrature with the current, and this component is detected by the SPE statistic. Once the channel is flagged, Eqs.~\eqref{eq:theoretical_value}--\eqref{eq:corrected_current} use only healthy-channel samples, so its phase does not enter the corrected current. This requires correct identification, a common phase among the healthy channels and time-aligned healthy-channel samples; a phase error shared by the healthy channels remains in the result. Section~\ref{sec:phase_drift} tests this with phase deviations measured against the reference current. Extending the method to frequency-domain correction would require a complex calibration model.

\begin{figure}[htbp]
\centering
\includegraphics[width=0.9\columnwidth]{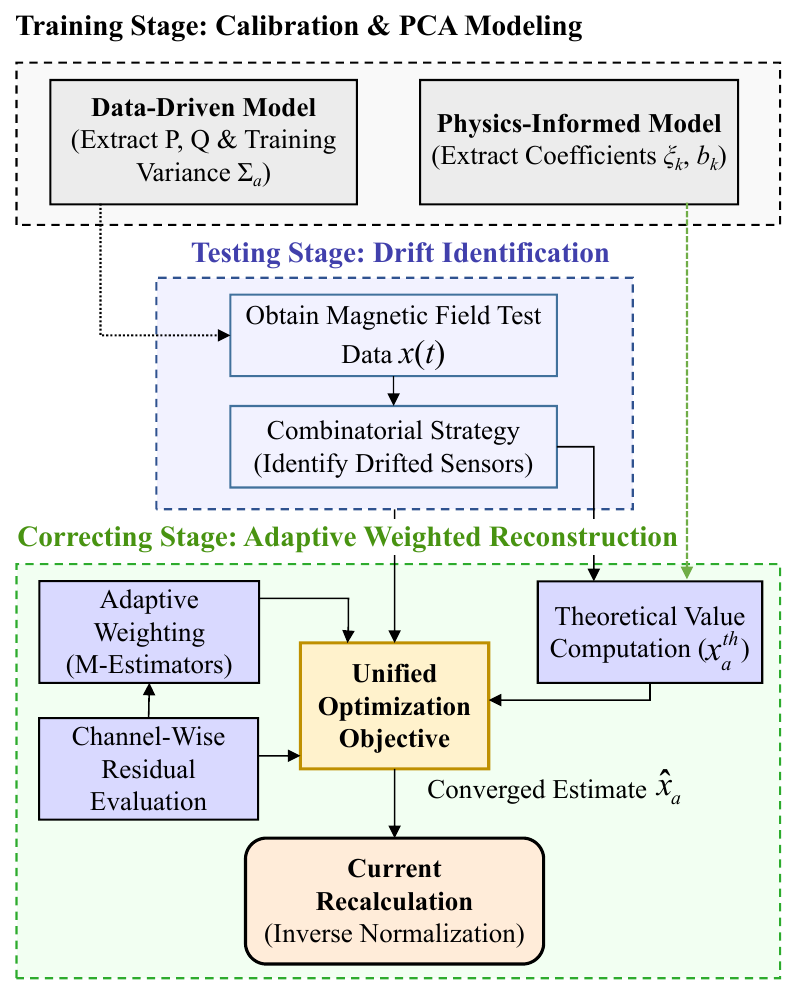}
\caption{Flowchart of the proposed drift-correction framework for MACS.}
\label{fig:Flowchart_error_self_correction}
\end{figure}

Under normal operating conditions, the sensing-channel outputs are strongly correlated because they are driven by the same conductor current and array geometry. Drift in one or more channels breaks this correlation, allowing the abnormal channels to be detected from the residual structure. On this basis, the framework in Fig.~\ref{fig:Flowchart_error_self_correction} contains an offline training stage and a correction stage. The offline stage uses healthy data to construct the PCA residual model and determine the SPE control limit. In the correction stage, drifted sensors are identified through residual analysis and a combinatorial search, and their corrupted outputs are then reconstructed with PIAWR.

Let $\mathbf{S} \in \mathbb{R}^{L \times N}$ denote the training data matrix collected under healthy conditions, where $L$ is the number of samples. After column-wise standardization using the training mean $\boldsymbol{\mu}$ and standard deviation $\boldsymbol{\sigma}$, the normalized matrix $\overline{\mathbf{S}}$ is obtained. The covariance matrix is eigendecomposed as
\[
\mathbf{Z}=\mathrm{Cov}(\overline{\mathbf{S}})=\mathbf{V}\mathbf{\Lambda}\mathbf{V}^{\mathrm{T}},
\]
where $\mathbf{V}$ contains the eigenvectors and $\mathbf{\Lambda}=\mathrm{diag}(\lambda_1,\ldots,\lambda_N)$ contains the eigenvalues in descending order. The number of retained principal components $m$ is selected such that
\[
\sum_{i=1}^{m}\lambda_i \Big/ \sum_{i=1}^{N}\lambda_i \geq \kappa.
\]
The first $m$ columns of $\mathbf{V}$ form the principal subspace $\mathbf{P}\in\mathbb{R}^{N\times m}$, while the remaining columns form the residual subspace $\mathbf{Q}\in\mathbb{R}^{N\times (N-m)}$.

For a test sample $\overline{\mathbf{x}}(t)$, the squared prediction error (SPE) statistic is defined as
\begin{equation}
\mathrm{SPE}(t)=\left\|\mathbf{Q}\mathbf{Q}^{\mathrm{T}}\overline{\mathbf{x}}(t)\right\|^2
\label{eq:spe_calc}
\end{equation}
Under healthy conditions, the residual projection should remain close to zero, i.e., $\mathbf{Q}^{\mathrm{T}}\overline{\mathbf{x}}(t)\approx \mathbf{0}$, and thus the corresponding SPE value should remain small. The control limit $\delta^2$ is determined using the weighted chi-squared approximation~\cite{Jackson1979}:
\begin{equation}
\delta^2=\theta_1\left[\frac{C_\alpha\sqrt{2\theta_2h_0^2}}{\theta_1}+1+\frac{\theta_2h_0(h_0-1)}{\theta_1^2}\right]^{1/h_0}
\label{eq:delta_limit}
\end{equation}
where $\theta_i=\sum_{j=m+1}^{N}\lambda_j^{\,i}$ for $i=1,2,3$, $h_0=1-2\theta_1\theta_3/(3\theta_2^2)$, and $C_\alpha$ is the upper $\alpha$-quantile of the standard normal distribution.

\begin{figure}[htbp]
\centering
\includegraphics[width=\columnwidth]{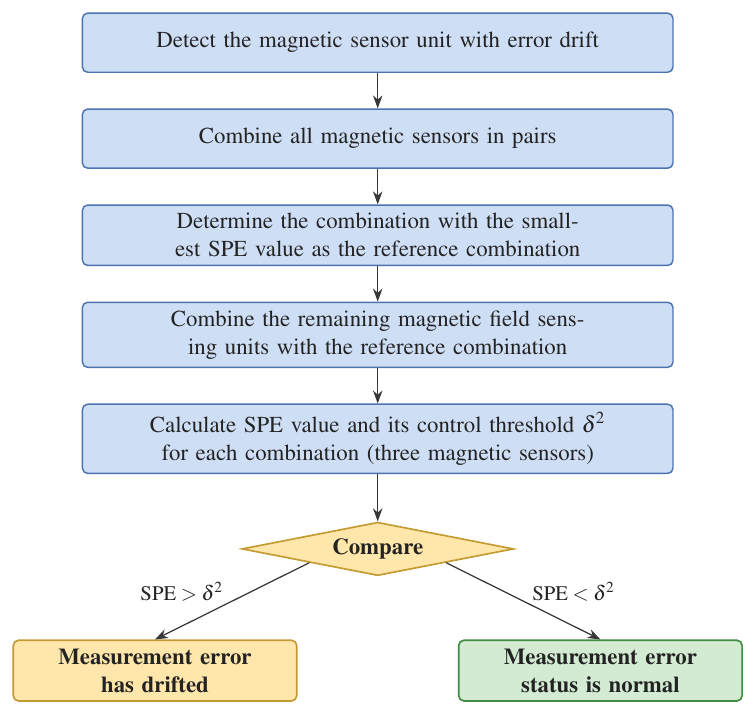}
\caption{Flowchart of drifted-channel identification based on combinatorial residual analysis.}
\label{fig:flowchart_identification}
\end{figure}

While the global SPE can indicate the existence of error drift, it cannot directly localize the drifted channels. To isolate the affected channels, a combinatorial identification strategy is adopted, as shown in Fig.~\ref{fig:flowchart_identification}. First, all channel pairs are enumerated, and the pair with the minimum cumulative SPE over the test interval is selected as the reference combination, which is assumed to consist of healthy channels. Each remaining channel is then combined with this reference pair to form a three-channel subset. If the SPE of the resulting subset exceeds the control limit, the added channel is classified as drifted; otherwise, it is regarded as normal.

\subsection{Physics-informed adaptive weighted reconstruction}
\label{sec:proposed}

After identifying the drifted channel set $\mathcal{A}=\{a_1,\ldots,a_K\}$ and the normal channel set $\mathcal{N}=\{1,\ldots,N\}\setminus\mathcal{A}$, the next task is to reconstruct the corrupted outputs of the drifted channels. For each drifted channel $a_k$, a local subset $\mathcal{C}_k=\{a_k\}\cup\mathcal{N}$ is constructed, containing the target drifted channel together with all normal channels. For this local subset with $N_k=|\mathcal{C}_k|$ channels, PCA is fitted to the corresponding columns of the healthy training dataset to obtain a local residual subspace matrix $\mathbf{Q}_k\in\mathbb{R}^{N_k\times (N_k-m_k)}$, where $m_k$ is determined using the same cumulative variance criterion. The matrix $\mathbf{Q}_k$ is partitioned row-wise into $\mathbf{Q}_a\in\mathbb{R}^{1\times (N_k-m_k)}$ corresponding to the drifted channel and $\mathbf{Q}_n\in\mathbb{R}^{(N_k-1)\times (N_k-m_k)}$ corresponding to the normal channels.

As baselines, two variants of SPE-minimization reconstruction are considered.
\emph{(i) Global SPE-minimization.} The conventional formulation~\cite{dunia1998} reconstructs each drifted channel $a_k$ using all remaining $N-1$ channels. Let $\mathbf{Q}$ denote the global residual subspace and partition it row-wise as $\mathbf{Q}=[\mathbf{Q}_{a_k};\mathbf{Q}_{-a_k}]$, where $\mathbf{Q}_{a_k}$ denotes the row associated with the target channel $a_k$, and $\mathbf{Q}_{-a_k}$ collects the rows corresponding to all remaining channels. Similarly, $\overline{\mathbf{x}}_{-a_k}(t)$ denotes the standardized observation vector formed by all channels except $a_k$. The resulting closed-form estimate is
\begin{equation}
\hat{x}_{a_k}^{\mathrm{global}}(t)=
-\left(\mathbf{Q}_{a_k}\mathbf{Q}_{a_k}^{\mathrm{T}}\right)^{-1}
\mathbf{Q}_{a_k}\mathbf{Q}_{-a_k}^{\mathrm{T}}\overline{\mathbf{x}}_{-a_k}(t)
\label{eq:global_spe}
\end{equation}
This formulation implicitly assumes that all non-target channels are healthy, and is therefore vulnerable to subspace contamination when multiple channels drift concurrently.

\emph{(ii) Local SPE-minimization.} To mitigate this contamination, a local-subset variant is considered in which the reconstruction is restricted to the subset $\mathcal{C}_k=\{a_k\}\cup\mathcal{N}$ containing only the identified healthy channels. The local residual subspace $\mathbf{Q}_k$ is partitioned as $[\mathbf{Q}_a;\mathbf{Q}_n]$ accordingly, and the estimate minimizes the residual norm:
\begin{equation}
\min_{\hat{x}_a}J_0=
\left\|\mathbf{Q}_a^{\mathrm{T}}\hat{x}_a+\mathbf{Q}_n^{\mathrm{T}}\overline{\mathbf{x}}_n\right\|^2
\label{eq:spe_min_conv}
\end{equation}
with closed-form solution
\begin{equation}
\hat{x}_a^{\mathrm{local}}(t)=
-\left(\mathbf{Q}_a\mathbf{Q}_a^{\mathrm{T}}\right)^{-1}
\mathbf{Q}_a\mathbf{Q}_n^{\mathrm{T}}\overline{\mathbf{x}}_n(t)
\label{eq:conventional_solution}
\end{equation}
Compared with Eq.~\eqref{eq:global_spe}, the local variant avoids including other drifted channels in the reconstruction basis. However, both variants treat all reconstructing channels equally and do not exploit the physical calibration relationship in Eq.~\eqref{eq:voltage_current}.

To address these limitations, the reconstruction problem is first formulated in terms of a drift variable $\mathbf{d}\in\mathbb{R}^{N_k}$. When sensor drift occurs, the observed standardized measurement can be modeled as
\[
\overline{\mathbf{x}}=\overline{\mathbf{x}}_0+\mathbf{d}+\boldsymbol{\epsilon},
\]
where $\overline{\mathbf{x}}_0$ is the healthy measurement and
$\boldsymbol{\epsilon}$ is measurement noise. Since healthy measurements satisfy
$\mathbf{Q}_k^{\mathrm{T}}\overline{\mathbf{x}}_0\approx\mathbf{0}$, the corrected
measurement should also satisfy
$\mathbf{Q}_k^{\mathrm{T}}(\overline{\mathbf{x}}-\mathbf{d})\approx\mathbf{0}$.
Accordingly, the unified reconstruction problem is expressed as
\begin{equation}
\min_{\mathbf{d}}
J=
\underbrace{\left\|\mathbf{Q}_k^{\mathrm{T}}(\overline{\mathbf{x}}-\mathbf{d})\right\|^2}_{J_{\mathrm{res}}}
+
\underbrace{\lambda(\mathbf{d}-\mathbf{d}^{\mathrm{th}})^{\mathrm{T}}\mathbf{\Sigma}^{-1}(\mathbf{d}-\mathbf{d}^{\mathrm{th}})}_{J_{\mathrm{reg}}}
\label{eq:unified_drift_objective}
\end{equation}
where $\mathbf{d}^{\mathrm{th}}$ is the drift prior inferred from the physical
calibration model, $\mathbf{\Sigma}$ is the covariance matrix estimated from
training data, and $\lambda \geq 0$ is the regularization parameter.

In the actual implementation, the reconstruction is performed in a channel-wise
manner. For each local subset, only the target drifted channel is treated as an
unknown variable, whereas the identified normal channels are kept fixed. Let
$\hat{x}_a$ denote the reconstructed standardized value of the target channel.
Optimizing the drift variable $d_a$ is then equivalent to optimizing the
reconstructed healthy value $\hat{x}_a=\bar{x}_a-d_a$. In the same way, the
calibration-based drift prior can be written equivalently through the
theoretical healthy value $x_{a_k}^{\rm th}(t)$.

In the scalar implementation, the regularization penalizes the deviation of $\hat{x}_a$ from $x_{a_k}^{\rm th}(t)$. Equation~\eqref{eq:unified_drift_objective} motivates this penalty, whereas the implemented scalar objective below specifies its actual scaling. The factor $\sigma_{a_k}^{-2}$ is retained as a channel-dependent tuning scale; it should not be interpreted as an independently measured prior precision. The selected $\lambda$ is therefore tied to the stated voltage units and preprocessing and must be reconsidered if that scaling changes.

To suppress the influence of unreliable normal channels, channel-wise adaptive
weighting is further introduced into the residual term. The corrected local
sample is composed of the reconstructed target value and the standardized
measurements of the normal channels. Therefore, the weighted scalar objective is
written as
\begin{equation}
\min_{\hat{x}_a} J =
\left\| \mathbf{Q}_a^{\rm T} \hat{x}_a
       + \widetilde{\mathbf{Q}}_n^{\rm T} \bar{\mathbf{x}}_n
\right\|^2
+ \lambda \, \sigma_{a_k}^{-2}
\left( \hat{x}_a - x_{a_k}^{\rm th}(t) \right)^2
\label{eq:scalar_objective_from_d}
\end{equation}
where $\widetilde{\mathbf{Q}}_n = \mathbf{W}^{1/2} \mathbf{Q}_n$,
and $\mathbf{W} = \mathrm{diag}(w_1, \ldots, w_{N_k - 1})$
is the diagonal matrix of adaptive channel weights introduced in the scalar
implementation. Here $\bar{\mathbf{x}}_n$ denotes the standardized measurements
of the normal channels, and $\sigma_{a_k}$ is the training-phase standard
deviation of the $a_k$-th channel.

The theoretical value $x_{a_k}^{\mathrm{th}}(t)$ is obtained by first estimating
the current from the identified normal channels and then predicting the
healthy output of the target drifted channel through the calibration model:
\begin{equation}
\begin{aligned}
\hat{i}^{\mathcal{N}}(t) &=
\frac{1}{|\mathcal{N}|}
\sum_{k\in\mathcal{N}}
\frac{u_k(t)-b_k}{\xi_k}, \\[4pt]
x_{a_k}^{\mathrm{th}}(t) &=
\frac{\xi_{a_k}\hat{i}^{\mathcal{N}}(t)+b_{a_k}-\mu_{a_k}}
{\sigma_{a_k}} .
\end{aligned}
\label{eq:theoretical_value}
\end{equation}
Here, $\hat{i}^{\mathcal{N}}(t)$ is the current estimate obtained from the
identified normal channels, and $x_{a_k}^{\mathrm{th}}(t)$ represents the
standardized output that the $a_k$-th channel is expected to produce under
healthy conditions. The parameters $\mu_{a_k}$ and $\sigma_{a_k}$ are the
training-phase mean and standard deviation of the $a_k$-th channel,
respectively.

The additional prior information in Eq.~\eqref{eq:theoretical_value} consists of the previously calibrated coefficients $\xi_k$ and $b_k$, which tie the channel responses to a common physical current scale. The current estimate itself is calculated from the same healthy-channel observations used by the residual term; it is not an independent measurement. Consequently, the two terms can have correlated errors. In an ideal noiseless rank-one array with exact calibration, the PCA and calibration predictions can coincide. The regularizer is useful when finite-sample estimation, noise, or model mismatch makes these predictions differ, but it cannot correct a common bias affecting every reference channel. Its contribution is tested in Section~\ref{sec:ablation}.

The physics-informed term is used as a soft regularizer rather than as a
replacement for the residual-consistency term. Although
$x_{a_k}^{\mathrm{th}}(t)$ provides a physically meaningful reference, it is
inferred from the measured normal-channel outputs and the pre-calibrated
voltage--current model, and may therefore be affected by calibration mismatch,
noise, and unmodeled disturbances. The proposed objective balances the two
terms: the residual term preserves the instantaneous cross-channel correlation,
whereas the regularization term discourages the reconstruction from moving toward
physically implausible values.

In addition to the physical regularization, the residual term is made adaptive.
Although the channels in $\mathcal{N}$ do not exhibit persistent drift, their
instantaneous samples may still be affected by noise, transient interference,
or local model mismatch. Treating all normal channels with equal confidence may
therefore propagate such disturbances into the reconstruction. The contribution
of each normal channel is thus adjusted according to its current residual
consistency.

At each iteration, the current estimate of the target channel is combined with
the standardized measurements of the normal channels to form the full local
observation vector
$\overline{\mathbf{x}}_{\mathrm{full}}=[\hat{x}_a;\,\overline{\mathbf{x}}_n]$.
This vector is projected onto the local residual subspace and then mapped back
to the channel space:
\begin{equation}
\mathbf{r}
=
\mathbf{Q}_k
\left(
\mathbf{Q}_k^{\mathrm{T}}\overline{\mathbf{x}}_{\mathrm{full}}
\right).
\label{eq:channel_residual}
\end{equation}
The vector $\mathbf{r}$ provides a channel-wise residual representation. A
larger component $r_j$ indicates that the corresponding channel contributes more
strongly to the violation of the local PCA residual consistency.

A robust residual scale is then estimated from the normal channels using the
median absolute deviation (MAD):
\[
\hat{\sigma}_r=
\frac{\mathrm{median}(|r_j|,\,j\in\mathcal{N})}{0.6745},
\]
where $r_j$ denotes the $j$-th element of $\mathbf{r}$. Since the residuals are
expected to be centered around zero under healthy behavior, this MAD-based
scale provides a robust alternative to the standard deviation and is less
sensitive to occasional large residuals. The standardized residual is defined
as $z_j=|r_j|/\hat{\sigma}_r$, and the adaptive channel weight is assigned using
the Huber rule:
\begin{equation}
w_j=
\begin{cases}
1, & z_j\leq c, \\[4pt]
c/z_j, & z_j>c ,
\end{cases}
\label{eq:huber}
\end{equation}
where $c=1.345$. Thus, channels with residuals within the normal range retain
full weight, whereas channels with unusually large residuals are down-weighted
rather than completely discarded. A floor value $w_{\min}=0.01$ is imposed to
avoid complete channel elimination, followed by unit-mean normalization
$w_j\leftarrow w_j/\mathrm{mean}(\mathbf{w})$. The resulting weights are used
to construct $\widetilde{\mathbf{Q}}_n=\mathbf{W}^{1/2}\mathbf{Q}_n$ in
Eq.~\eqref{eq:scalar_objective_from_d}.

For a fixed weight matrix $\mathbf{W}$, the scalar objective in
Eq.~\eqref{eq:scalar_objective_from_d} is a quadratic function of
$\hat{x}_a$. Taking the derivative with respect to $\hat{x}_a$ and setting it
to zero gives the following normal equation:
\begin{equation}
\left(
\mathbf{Q}_a\mathbf{Q}_a^{\mathrm{T}}
+
\lambda\sigma_{a_k}^{-2}
\right)\hat{x}_a
=
-\mathbf{Q}_a\widetilde{\mathbf{Q}}_n^{\mathrm{T}}\overline{\mathbf{x}}_n
+
\lambda\sigma_{a_k}^{-2}x_{a_k}^{\mathrm{th}}(t).
\label{eq:normal_equation}
\end{equation}
This equation shows explicitly that the reconstructed value is determined by
two sources of information: the weighted PCA residual consistency from the
normal channels and the calibration-based theoretical value. For
single-channel reconstruction, Eq.~\eqref{eq:normal_equation} is a scalar
linear equation. Its solution is unique because
$\mathbf{Q}_a\mathbf{Q}_a^{\mathrm{T}}+\lambda\sigma_{a_k}^{-2}>0$ for
$\lambda>0$.

Since Eq.~\eqref{eq:unified_drift_objective} is a regularized quadratic
objective, it has a unique minimizer when $\lambda>0$ and
$\mathbf{\Sigma}^{-1}$ is positive definite. In the proposed channel-wise
implementation, this property is reflected by the scalar normal equation in
Eq.~\eqref{eq:normal_equation}. This uniqueness holds for fixed weights. Multiplying the healthy-channel residual basis by $\mathbf{W}^{1/2}$ defines the implemented Huber-rule weighting scheme, not the minimization of a standard Huber loss over the complete iteration; convergence of the reweighted procedure is shown empirically by the curves below.
\subsection{Implementation details}
\label{sec:implementation}

Because the weight matrix $\mathbf{W}$ depends on the current estimate through Eq.~\eqref{eq:channel_residual}, PIAWR is implemented iteratively. The iteration is initialized by the local SPE-minimization solution in Eq.~\eqref{eq:conventional_solution}. At each iteration, the current estimate is combined with the normal-channel measurements to form $\overline{\mathbf{x}}_{\mathrm{full}}$, from which the residual vector $\mathbf{r}$ is computed using Eq.~\eqref{eq:channel_residual}. The MAD scale and Huber weights in Eq.~\eqref{eq:huber} are then updated, and the weighted residual matrix $\widetilde{\mathbf{Q}}_n$ is rebuilt. The updated reconstruction is obtained by solving Eq.~\eqref{eq:normal_equation}, followed by a damped update
\begin{equation}
\hat{x}_a^{(\ell)}=\alpha_d\hat{x}_a^{\mathrm{new}}+(1-\alpha_d)\hat{x}_a^{(\ell-1)}
\label{eq:damped_update}
\end{equation}
to suppress oscillatory behavior between successive iterations. Candidate selection and termination follow the evaluated implementation. The iteration terminates when the relative change between two successive estimates falls below $\epsilon$ or when the maximum iteration number $I_{\max}$ is reached. In this work, the typical settings are $\alpha_d=0.7$, $\epsilon=10^{-6}$, and $I_{\max}=20$.

After convergence, the reconstructed standardized output is transformed back to the physical voltage domain via $\hat{u}_{a_k}(t)=\hat{x}_a^*(t)\sigma_{a_k}+\mu_{a_k}$, and the corrected current is recalculated as
\begin{equation}
\hat{i}_{\mathrm{corr}}(t)=\frac{1}{N}\sum_{k=1}^{N}\frac{\hat{u}_k(t)-b_k}{\xi_k}
\label{eq:corrected_current}
\end{equation}
where $\hat{u}_k(t)=u_k(t)$ for $k\in\mathcal{N}$, while $\hat{u}_k(t)$ is the
reconstructed voltage output for $k\in\mathcal{A}$. Here
Eq.~\eqref{eq:corrected_current} adopts an equal-weight averaging form because
each channel has been individually calibrated so that $(u_k-b_k)/\xi_k$
provides a direct current estimate. This averaging form is consistent with the
voltage-domain reconstruction adopted above and avoids introducing additional
array-inversion weights into the correction stage.

\section{Experimental setup and dataset preparation}
\label{sec:experiment_setup}

\begin{figure}[htbp]
\centering
\includegraphics[width=0.8\columnwidth]{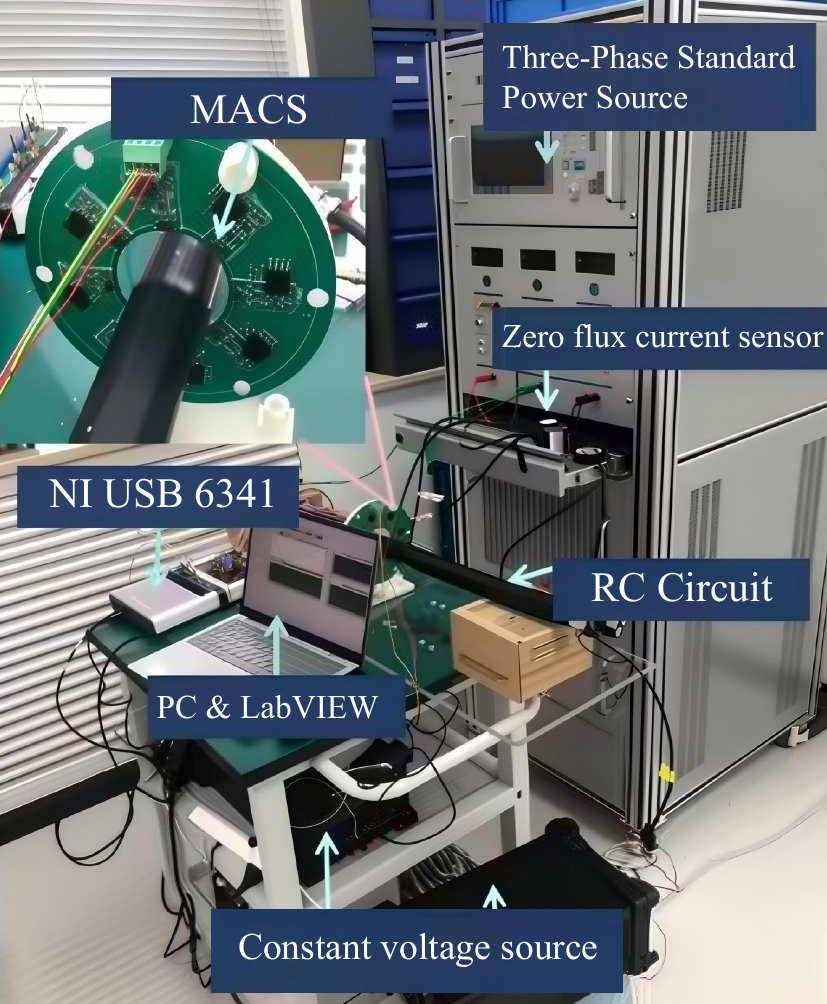}
\caption{Experimental platform for validating the proposed MACS drift-correction method, including the current source, circular magnetic-array sensor, reference zero-flux current sensor, and data-acquisition system.}
\label{fig:platform}
\end{figure}

The experimental platform is illustrated in Fig.~\ref{fig:platform}. A three-phase standard power source is used to generate the test current, and the conductor under test is positioned at the center of the circular MACS. The MACS prototype consists of $N=8$ TMR-based magnetic sensing units uniformly arranged on a circular printed circuit board, with each sensing unit oriented tangentially to the ring. The sensing and conditioning circuits are powered by a constant-voltage source. The MACS output voltages and the reference current from a zero-flux current sensor are acquired using an NI USB-6341 data acquisition card and recorded by a LabVIEW-based program on the PC. An RC circuit is incorporated for signal conditioning during the experiment.

\begin{figure}[ht]
\centering
\includegraphics[width=\columnwidth]{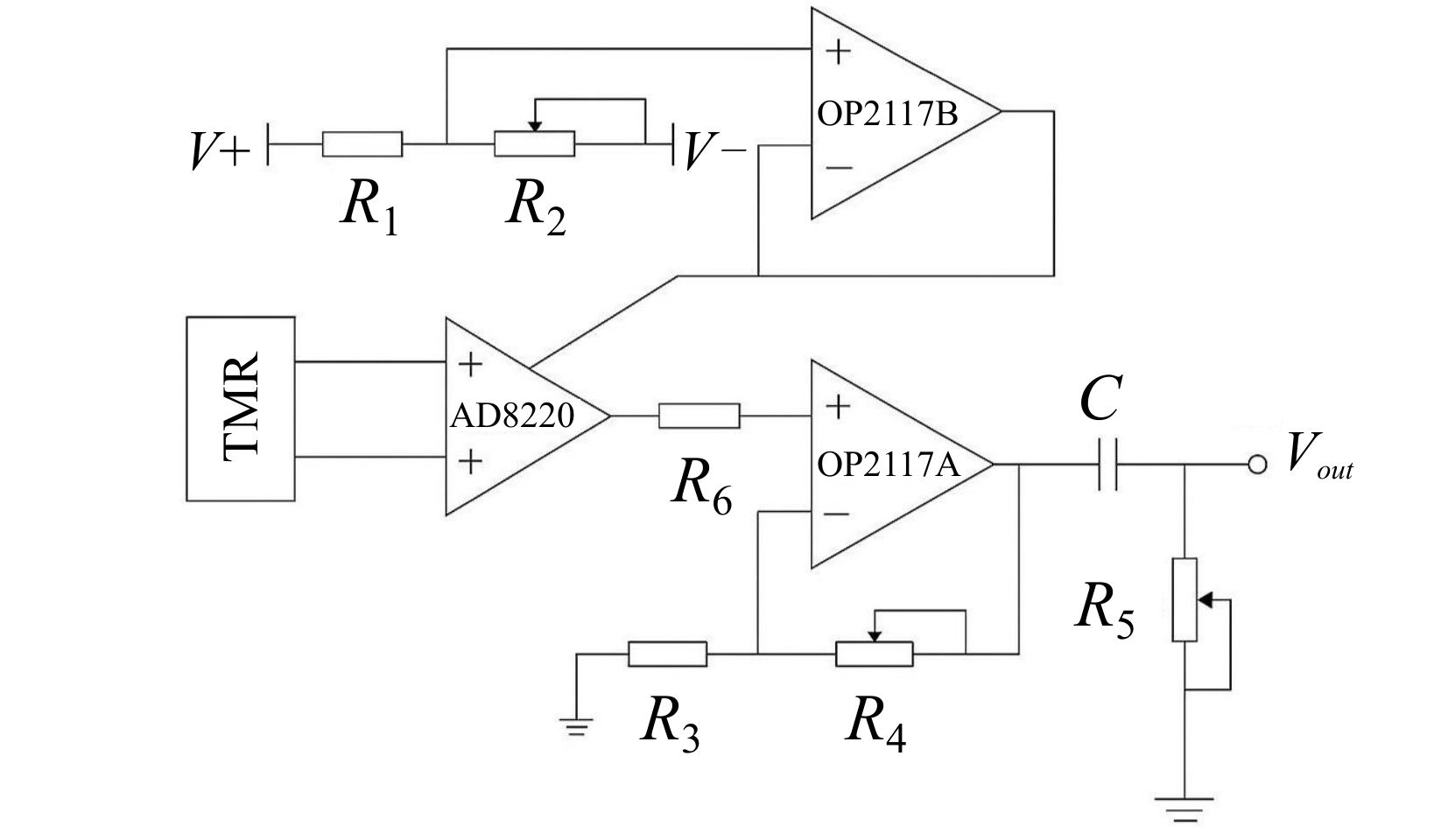}
\caption{Electrical circuit of the TMR-based sensing unit used in the MACS prototype. The signal-conditioning chain includes differential amplification, gain adjustment, and RC filtering. The adjustable resistors $R_4$ and $R_5$ introduce controlled changes in the conditioning-circuit response; this is not a TMR aging test.}
\label{fig:circuit}
\end{figure}

Each magnetic sensing unit is built on a TMR2102 magnetoresistive chip, with a measurement range of $\pm$3\,mT and a sensitivity of 49\,mV/V/mT. The signal-conditioning circuit is shown in Fig.~\ref{fig:circuit}. The magnetic field is first converted into a voltage signal by the TMR element, followed by differential amplification using an AD8220, additional gain stages, and RC filtering. To introduce controlled changes in the signal-conditioning response, resistors $R_4$ and $R_5$ of the selected sensing units were adjusted. Since $R_5$ is part of the output RC network, adjusting it also shifts the channel phase (Section~\ref{sec:phase_drift}). These adjustments validate correction of the resulting time-domain errors, rather than irreversible degradation of the TMR material.

\begin{figure*}[t]
\centering
\includegraphics[width=\textwidth]{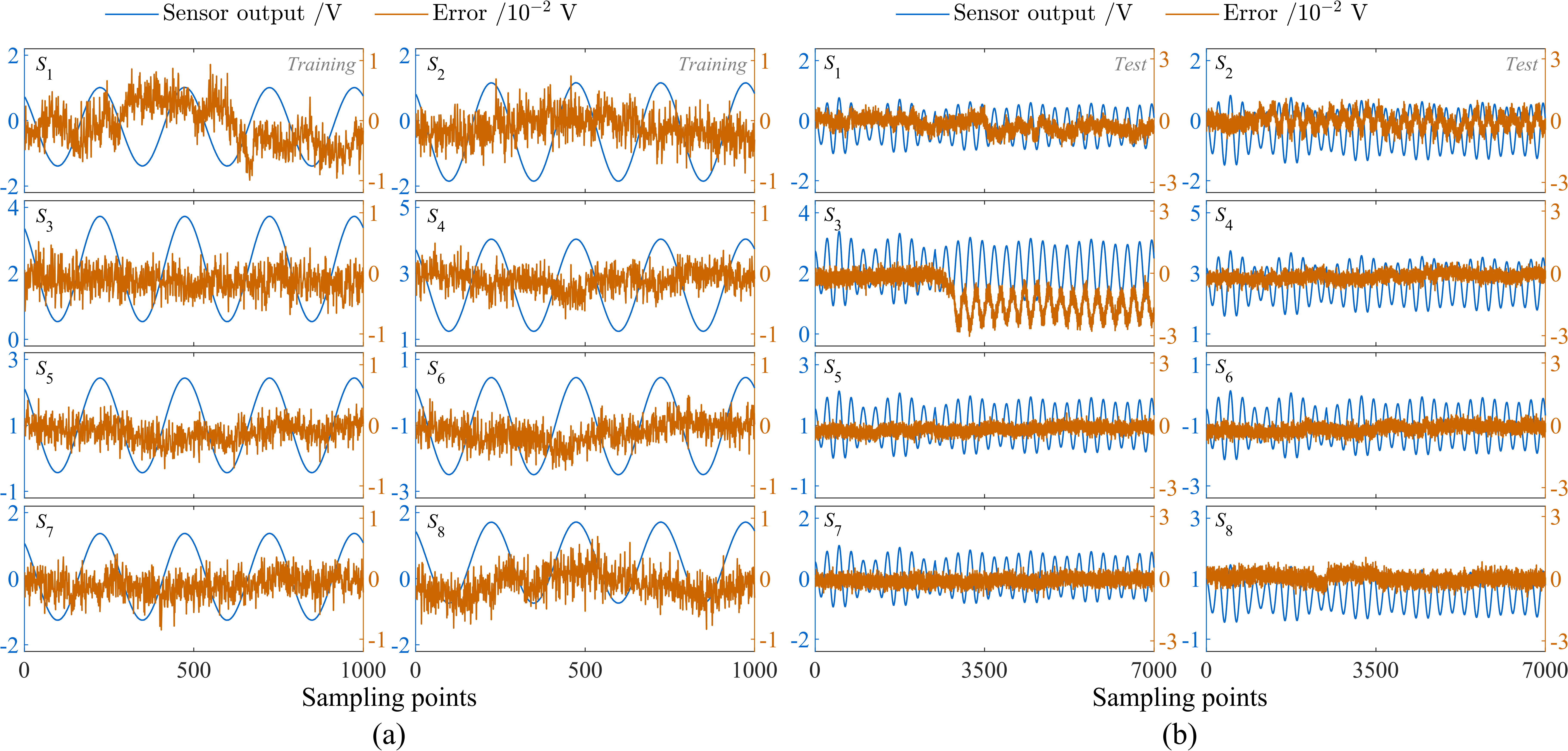}
\caption{Training and test sensor outputs of all eight channels.
(a)~Training data collected under healthy conditions for PCA residual modeling.
(b)~Test data with intentionally introduced drift in $S_2$ and $S_3$.
In both panels, the left axis shows the measured output voltage and the right
axis shows deviations from the calibrated reference values.}
\label{fig:combined_data}
\end{figure*}

A calibration procedure is first performed to determine the linear mapping coefficient $\xi_k$ and offset $b_k$ of each sensing channel in Eq.~\eqref{eq:voltage_current}. By measuring the fundamental output amplitude under a known reference current and repeating the calibration over different frequencies, a stable voltage--current mapping is established for each channel. The resulting current-measurement error is on the order of $8\times10^{-4}$, which is small enough for the subsequent reconstruction experiments.

The calibrated healthy data are then used to construct the training dataset for PCA modeling. Specifically, the reference current waveform $i(t)$ measured by the zero-flux current sensor is substituted into Eq.~\eqref{eq:voltage_current} to define the reference voltage output of each sensing unit as
\begin{equation}
u_{r,k}(t)=\xi_k i(t)+b_k .
\label{eq:reference_voltage}
\end{equation}
To enrich the excitation pattern of the training data, the current amplitude is modulated by a sinusoidal exponential-decay envelope. As shown in Fig.~\ref{fig:combined_data}(a), the output voltage data from all eight calibrated sensing units under healthy conditions are recorded to construct the training data matrix $\mathbf{S}\in\mathbb{R}^{L\times N}$.

The test datasets are constructed by introducing controlled drift into selected
sensing channels through resistor adjustment. The basic validation case involves
concurrent drift in $S_2$ and $S_3$, as shown in
Fig.~\ref{fig:combined_data}(b). Additional multi-channel drift cases are also
prepared to evaluate the robustness of the proposed method under reduced
healthy-channel redundancy. In the reconstruction stage, once the drifted and
normal channel sets are identified, the theoretical value
$x_{a_k}^{\mathrm{th}}(t)$ required by the physics-informed regularization term
is computed from the calibrated coefficients and the measured outputs of the
identified normal channels according to Eq.~\eqref{eq:theoretical_value}. The
detailed identification and reconstruction results based on these datasets are
presented in Section~\ref{sec:results}.

\section{Results and discussion}
\label{sec:results}

\subsection{Drift identification}
\label{sec:identification_results}

Fig.~\ref{fig:combined_data}(b) shows the test outputs of all eight channels
under the basic two-channel drift case. The voltage deviations from the
calibrated reference values are plotted to provide a visual diagnostic of the
controlled drift introduced in the experiment. These reference deviations are
used here only for interpretation and verification; the subsequent drift
identification procedure relies on the PCA-based SPE statistics rather than on
prior knowledge of the drifted channels. As shown in Fig.~\ref{fig:combined_data}(b), $S_2$ and $S_3$ exhibit clear
deviations from their calibrated reference outputs. Specifically, the deviation
of $S_2$ fluctuates approximately between $-0.011$\,V and $0.010$\,V, whereas
that of $S_3$ remains within approximately $-0.028$\,V to $-0.013$\,V. In
contrast, the remaining six channels ($S_1$, $S_4$--$S_8$) maintain deviations
close to zero throughout the test period, which is consistent with their
normal operating conditions in the controlled experiment.

\begin{figure}[!t]
\centering
\includegraphics[width=0.9\columnwidth]{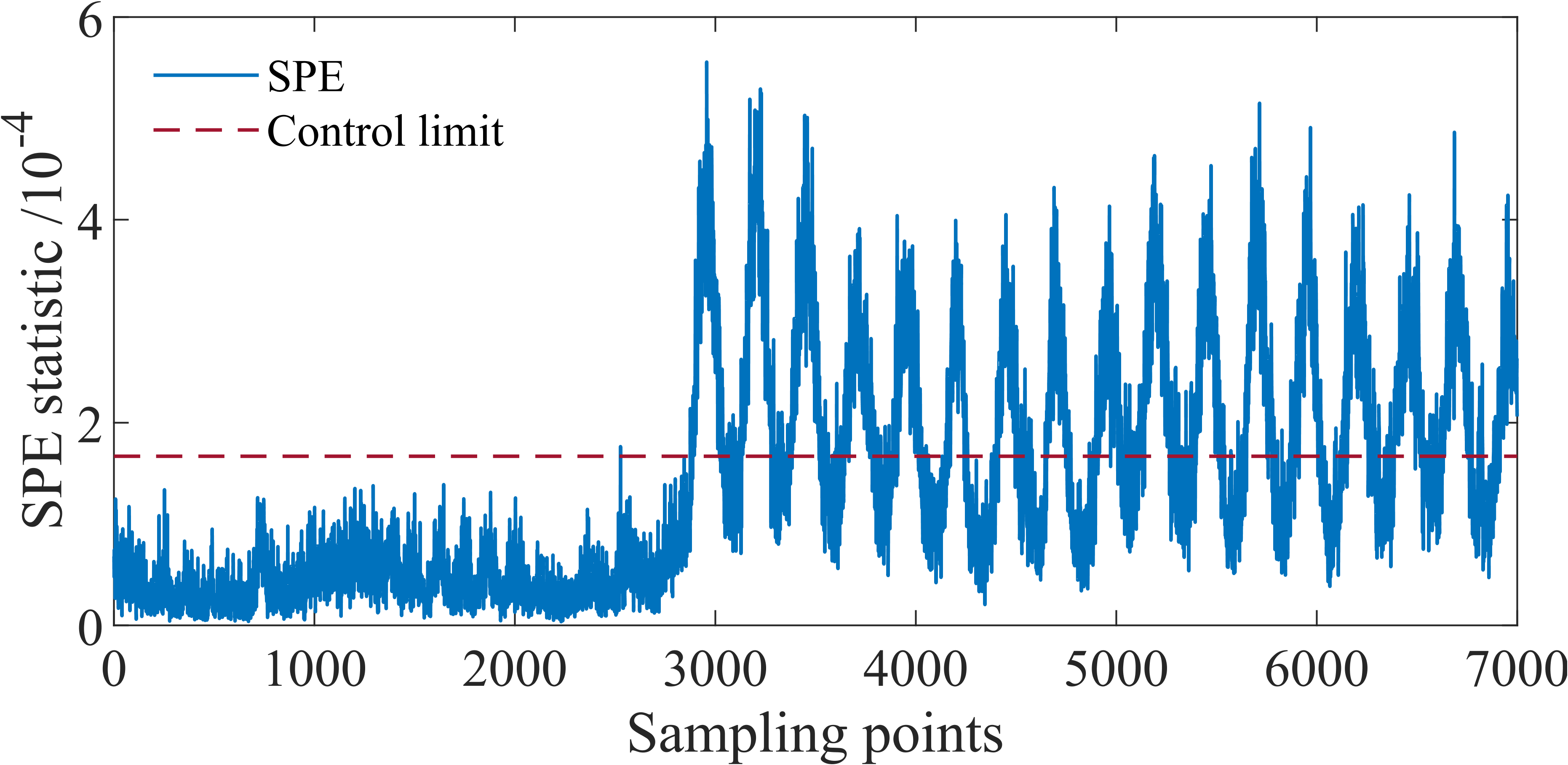}
\caption{Overall SPE time series of the full eight-channel array under test conditions. The dashed line denotes the 99\% control limit.}
\label{fig:spe_statistics}
\end{figure}

Based on the SPE statistics computed from Eqs.~\eqref{eq:spe_calc}--\eqref{eq:delta_limit}, the overall SPE of the test data is evaluated and presented in Fig.~\ref{fig:spe_statistics}. The SPE time series consistently exceeds the control limit $\delta^2$ across the entire test interval, showing that at least one channel has drifted. The SPE values also exhibit periodic fluctuations correlated with the current waveform envelope, which suggests that the drift-induced errors are amplitude-dependent rather than purely additive.

\begin{figure}[!b]
\centering
\includegraphics[width=0.82\columnwidth]{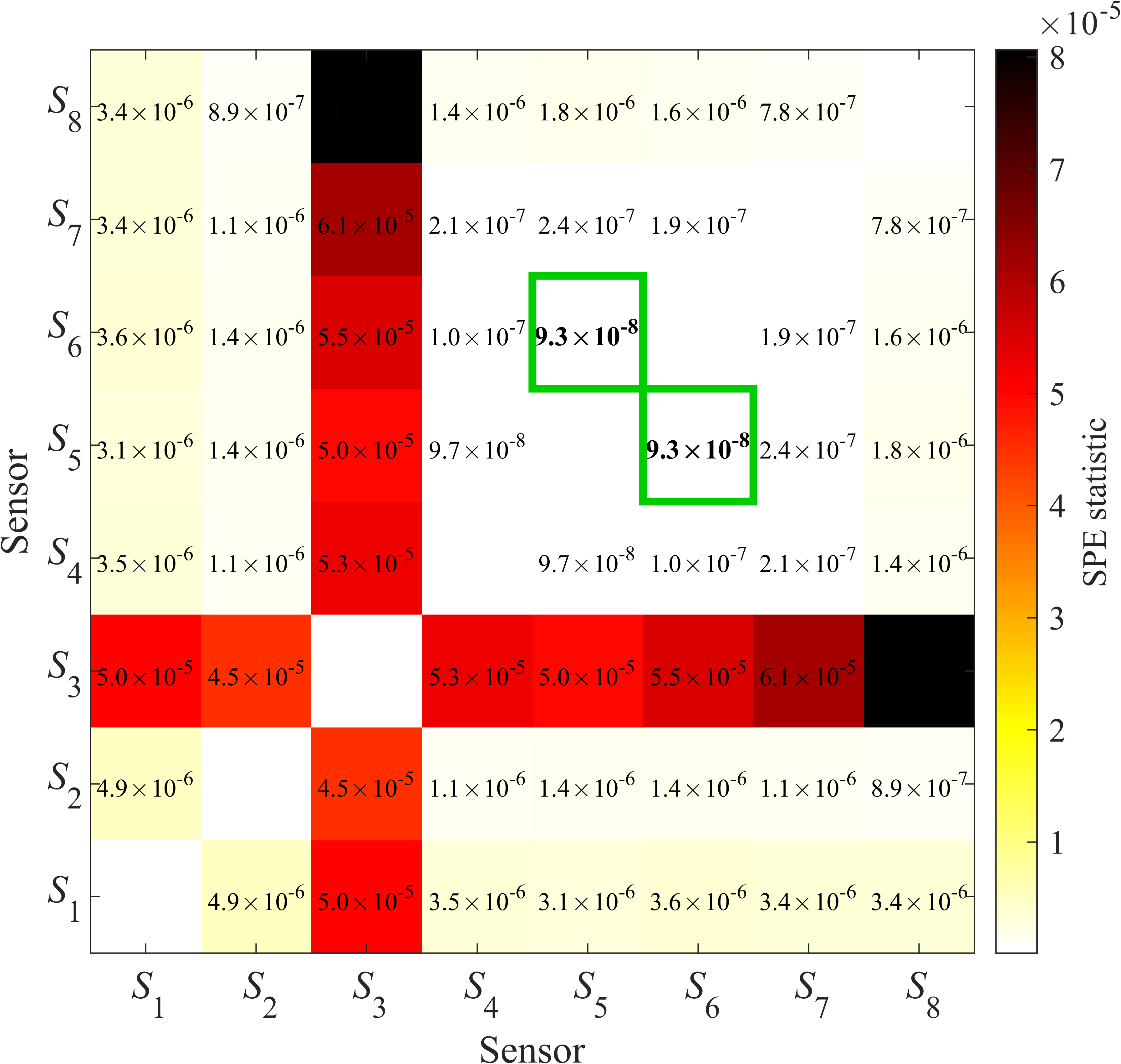}
\caption{Pairwise cumulative-SPE heat map used for reference-pair selection. The minimum value identifies the most reliable channel pair ($S_5$, $S_6$).}
\label{fig:spe_heatmap}
\end{figure}

To isolate the specific drifted channels, the pairwise combinatorial identification strategy described in Section~\ref{sec:problem_formulation} is applied. The resulting cumulative-SPE heat map is presented in Fig.~\ref{fig:spe_heatmap}. Each cell represents the cumulative SPE of the corresponding channel pair over the test period. The combination of $S_5$ and $S_6$ yields the minimum cumulative SPE of $9.32\times10^{-8}$, whereas pairs involving $S_2$ or $S_3$ produce values on the order of $10^{-1}$, corresponding to a separation of approximately seven orders of magnitude. Accordingly, $S_5$ and $S_6$ are selected as the reference combination.

\begin{figure}[!htb]
\centering
\includegraphics[width=\columnwidth]{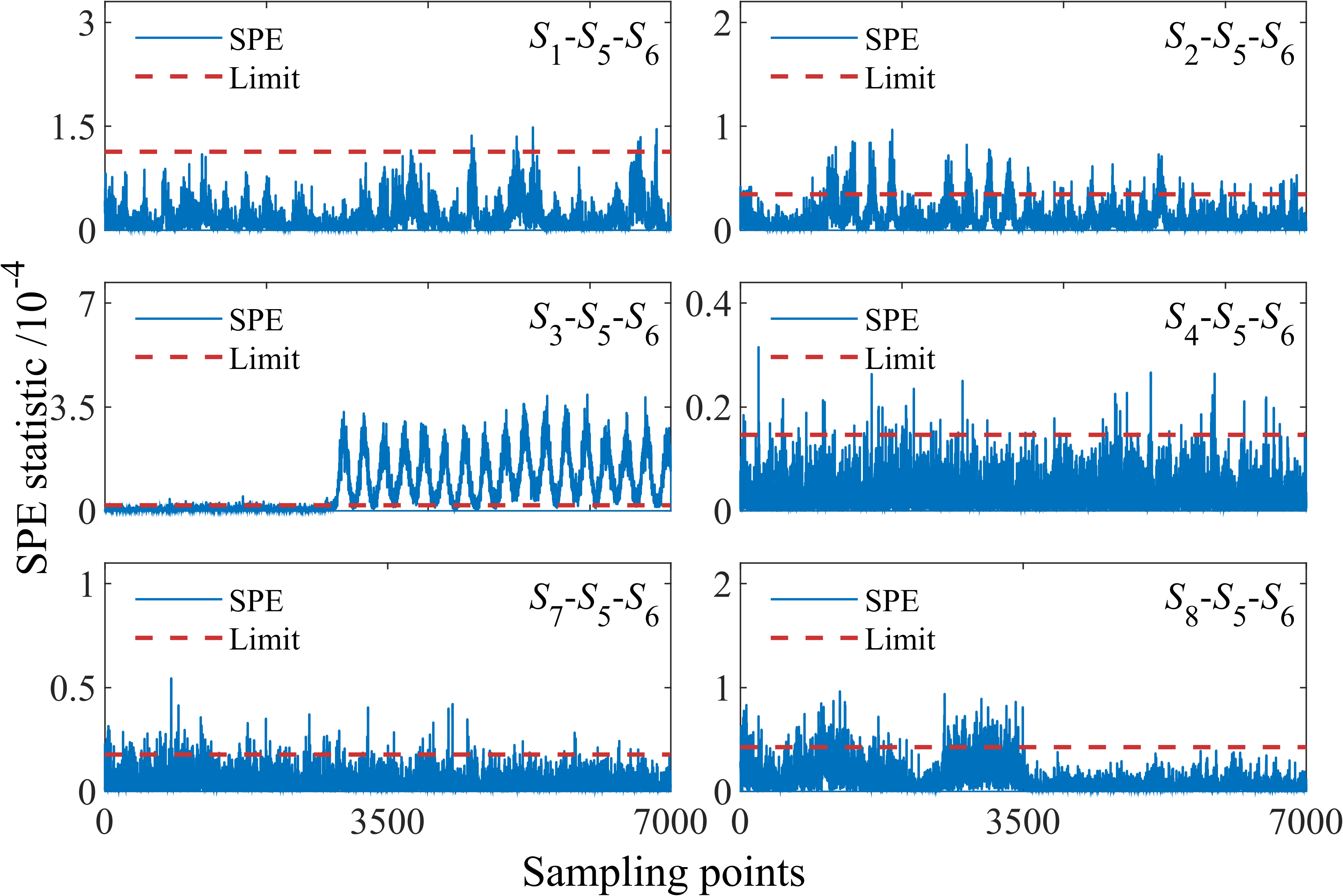}
\caption{Three-channel subset SPE time series used for drifted-channel identification. Each subplot shows the SPE obtained by combining one candidate channel with the reference pair ($S_5$, $S_6$). The subsets containing $S_2$ and $S_3$ consistently exceed the threshold, confirming them as drifted channels.}
\label{fig:trio_identification}
\end{figure}

Subsequently, each of the remaining six channels is combined with the reference pair ($S_5$, $S_6$) to form three-channel subsets, and the SPE of each subset is evaluated against the control limit. The subsets containing $S_2$ and $S_3$ exceed the control limit by more than three orders of magnitude, whereas all other subsets remain well below the threshold, as illustrated in Fig.~\ref{fig:trio_identification}. The identified drifted set is therefore $\mathcal{A}=\{S_2,\,S_3\}$, and the normal set is $\mathcal{N}=\{S_1,\,S_4,\,S_5,\,S_6,\,S_7,\,S_8\}$.

\subsection{Offline calibration of the regularization parameter}
\label{sec:lambda_offline_calibration}

Before reconstruction, the regularization parameter $\lambda$ in the PIAWR objective (Eq.~\eqref{eq:scalar_objective_from_d}) has to be fixed. In practical use, a high-accuracy reference current sensor such as a zero-flux current transformer is usually unavailable, so $\lambda$ cannot be tuned from reference-current measurements during correction.

To address this issue, an offline self-calibration strategy is adopted to determine a fixed value of $\lambda$ before correction. The key idea is to use only healthy training data to construct synthetic drift scenarios, and then evaluate the reconstruction performance under different candidate $\lambda$ values in a cross-validation manner. Once calibrated offline, the selected $\lambda$ is fixed during the correction stage, so that no external reference sensor is required.
Specifically, let the healthy training dataset consist of $L=1000$ samples collected from $N=8$ channels under healthy conditions. For each channel, the measurement-noise level is first estimated from the deviation between the measured voltage and the calibrated reference voltage:
\begin{equation}
\sigma_{\mathrm{noise},k}
=
\mathrm{std}\!\left(
u_k(t)-\xi_k i(t)-b_k
\right)
\label{eq:noise_estimation}
\end{equation}
where $\sigma_{\mathrm{noise},k}$ denotes the estimated noise standard deviation of the $k$-th channel. This step provides a realistic noise scale for constructing synthetic validation scenarios.

Next, the healthy dataset is partitioned into $K=5$ folds. In each fold, four subsets are used for model construction and one subset is used for validation. For each validation subset, synthetic drift is injected into designated abnormal channels, while stochastic noise is injected into the remaining normal channels. For a drifted channel, the synthetically corrupted measurement is constructed as
\begin{equation}
\tilde{u}_k(t)=(1+\alpha_g)u_k(t)+\Delta b
\label{eq:synthetic_drift}
\end{equation}
where $\alpha_g$ denotes the gain-drift coefficient and $\Delta b$ denotes the offset drift. For a normal channel, the measurement is perturbed according to the estimated noise level:
\begin{equation}
\tilde{u}_j(t)=u_j(t)+\sigma_{\mathrm{noise},j}\mathcal{N}(0,1)
\label{eq:synthetic_noise}
\end{equation}
where $\mathcal{N}(0,1)$ denotes a standard Gaussian random variable.

Let $\mathcal{D}$ denote the set of all synthetic drift scenarios. For each combination of fold, drift scenario, and candidate $\lambda$, the complete PIAWR reconstruction procedure is executed, and the reconstructed current is compared against the original healthy validation current. Since the synthetic corruption is injected into originally healthy data, the uncorrupted validation samples naturally serve as the ground truth, and no additional reference sensor is required. To summarize the performance over all folds and all synthetic drift scenarios, the averaged RMSE is defined as
\begin{equation}
\bar{e}(\lambda)
=
\frac{1}{K|\mathcal{D}|}
\sum_{f=1}^{K}
\sum_{d\in\mathcal{D}}
\mathrm{RMSE}^{(f,d)}(\lambda)
\label{eq:avg_rmse_lambda}
\end{equation}
where $f$ and $d$ index the fold and the drift scenario, respectively.

A set of candidate regularization parameters is considered over a logarithmically spaced range. As $\lambda$ increases, the averaged RMSE generally decreases at first and then gradually saturates. Selecting the minimum of $\bar{e}(\lambda)$ would often place $\lambda$ in the large-value regime, where the marginal improvement is small and the reconstruction becomes increasingly dominated by the physics prior. A knee-point criterion is therefore used to choose a practical fixed value of $\lambda$. The knee-point parameter is selected as the smallest $\lambda$ that achieves a prescribed proportion $\eta$ of the total improvement:
\begin{equation}
\lambda_{\mathrm{knee}}
=
\min\left\{
\lambda:
\bar{e}(0)-\bar{e}(\lambda)
\geq
\eta\left[\bar{e}(0)-\min_{\lambda'}\bar{e}(\lambda')\right]
\right\}
\label{eq:knee_lambda}
\end{equation}
where $\eta=0.9$ is used in this work.

\begin{figure}[!htb]
\centering
\includegraphics[width=0.9\columnwidth]{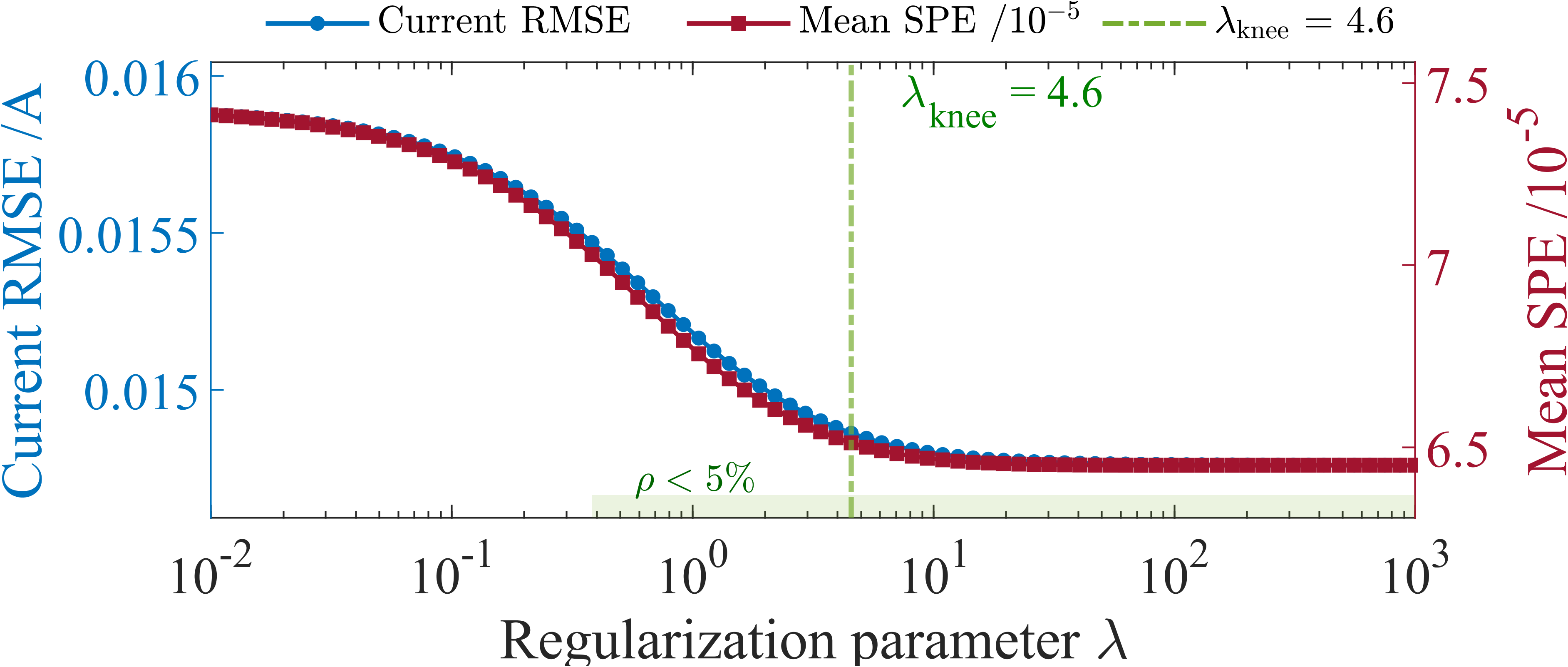}
\caption{Cross-validated current RMSE and mean SPE versus the regularization parameter $\lambda$. The RMSE decreases rapidly in the low-$\lambda$ region and then gradually saturates, while the mean SPE remains nearly unchanged. The vertical dashed line marks the knee-point value $\lambda_{\mathrm{knee}}=4.6$.}
\label{fig:cv_rmse_spe}
\end{figure}

Fig.~\ref{fig:cv_rmse_spe} shows the averaged current RMSE and mean SPE as functions of $\lambda$. The RMSE decreases rapidly in the low-$\lambda$ region and then gradually approaches a plateau, so most of the attainable reconstruction benefit is obtained before $\lambda$ becomes large. By contrast, the mean SPE remains nearly unchanged over the examined range. Thus, increasing $\lambda$ mainly changes the reconstruction bias--variance trade-off rather than further improving residual consistency. Using the knee-point criterion in Eq.~\eqref{eq:knee_lambda}, the selected fixed value is $\lambda_{\mathrm{knee}}=4.6$.

The performance degradation relative to the best observed value remains below
5\% over approximately $[0.38,1000]$, so the reconstruction performance is not
highly sensitive to the exact choice of $\lambda$ over a wide range.

\begin{figure}[htbp]
\centering
\includegraphics[width=0.8\columnwidth]{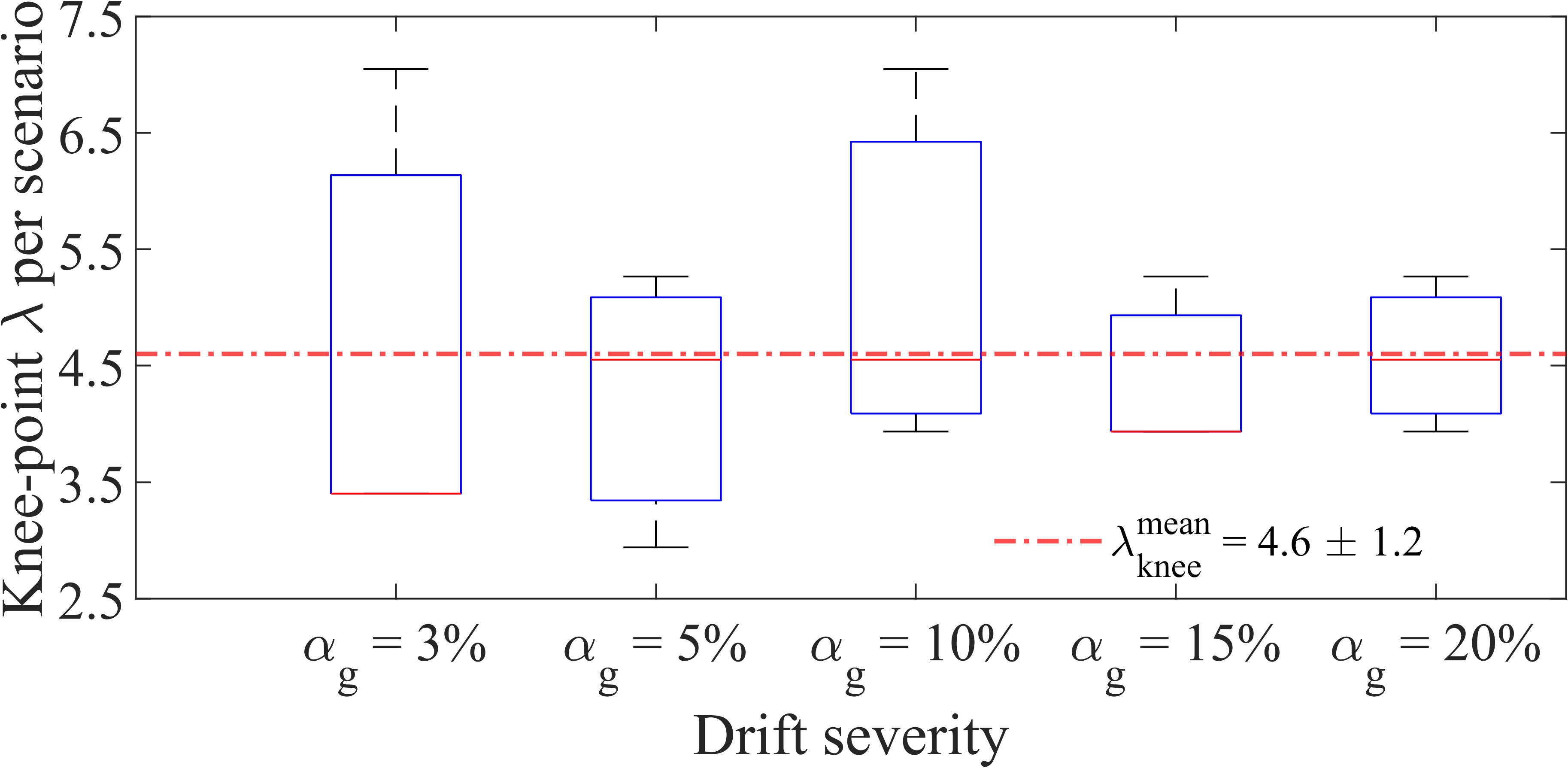}
\caption{Consistency of the knee-point parameter under different synthetic gain-drift levels. Each boxplot summarizes the distribution of the selected knee-point values over different offset-drift settings and cross-validation folds. The dashed line marks the final fixed value $\lambda=4.6$.}
\label{fig:cv_consistency}
\end{figure}

Fig.~\ref{fig:cv_consistency} further summarizes the scenario-wise consistency of the selected knee-point values under different synthetic gain-drift levels. The knee-point parameter remains concentrated around $4.6\pm1.22$, supporting the use of a single fixed parameter across the synthetic drift conditions considered here.

Following the above offline calibration procedure, the
fixed value $\lambda = 4.6$ is adopted throughout the subsequent
reconstruction stage. This strategy does not require any
reference current sensor during correction, because the
regularization parameter is determined once during the
calibration stage using only healthy training data and
synthetic drift injection.

This parameter choice is conditional on the calibrated healthy model and the synthetic scenarios used for selection. The gain/offset consistency check in Fig.~\ref{fig:cv_consistency} does not establish a universal optimum for time-varying drift, altered noise statistics, or a changed installation geometry. The additional tests reuse the fixed parameter and thus test its transfer to those conditions, and Section~\ref{sec:detection_boundary} evaluates gain/offset amplitude and noise mismatch on the tested healthy record.

\subsection{Reconstruction behavior}
\label{sec:reconstruction_results}

With the drifted channels identified in Section~\ref{sec:identification_results} and the regularization parameter calibrated as $\lambda = 4.6$ in Section~\ref{sec:lambda_offline_calibration}, reconstruction is performed on the two drifted channels $S_2$ and $S_3$. For each drifted channel, a local subset is formed by combining the drifted channel with all six normal channels. Each local PCA model is fitted to the corresponding healthy training columns, and the reconstruction follows the procedures described in Section~\ref{sec:proposed}.

\begin{figure}[htbp]
\centering
\includegraphics[width=0.8\columnwidth]{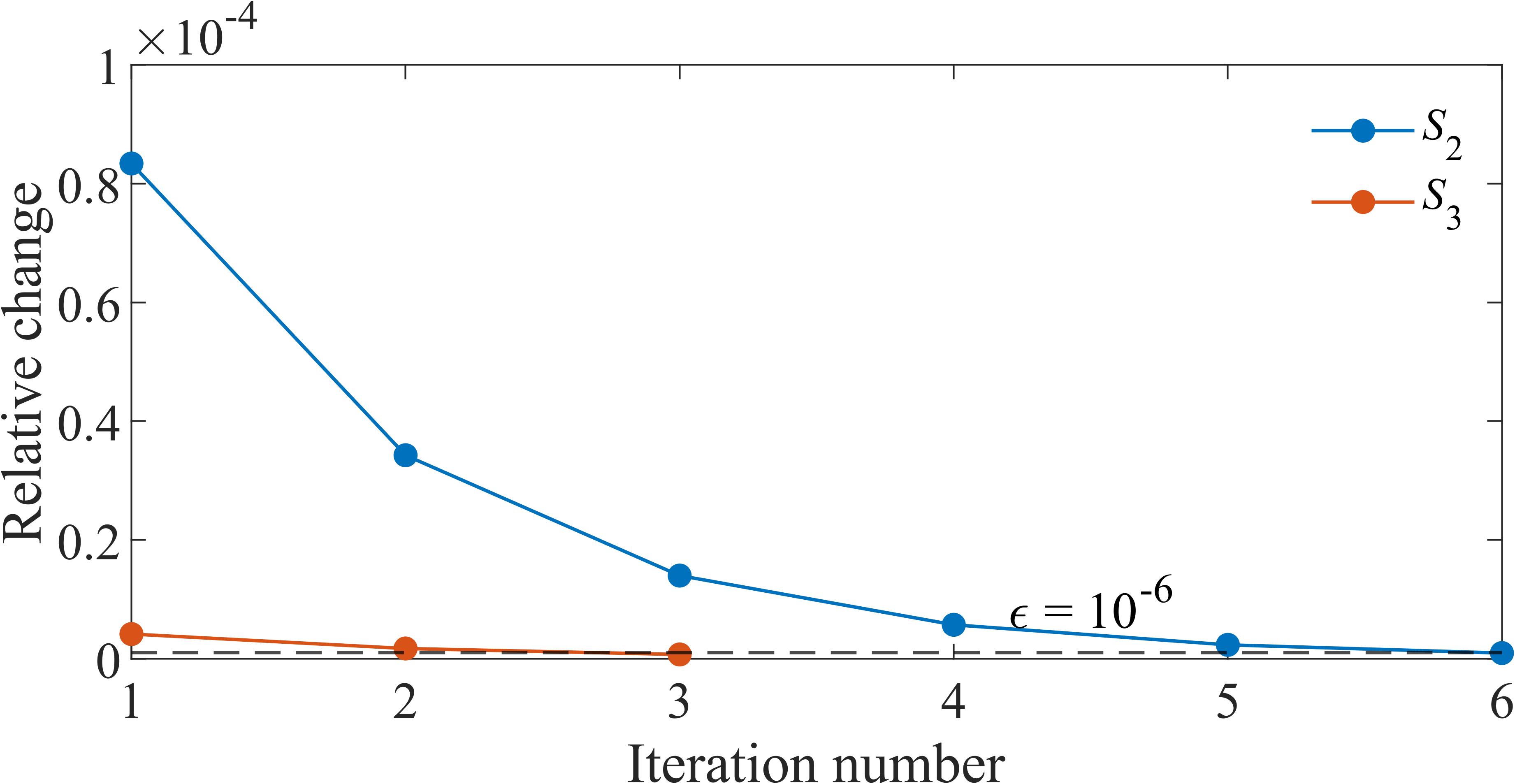}
\caption{Convergence of the iterative reconstruction algorithm for drifted channels $S_2$ and $S_3$. The relative-change metric decreases steadily and falls below the prescribed threshold within approximately 6 iterations.}
\label{fig:convergence}
\end{figure}

To examine the convergence of the proposed iterative reconstruction, Fig.~\ref{fig:convergence} shows the evolution of the relative-change metric for the drifted channels $S_2$ and $S_3$. The metric is defined as
\begin{equation}
\eta^{(\ell)} = \frac{|\hat{x}_a^{(\ell)} - \hat{x}_a^{(\ell-1)}|}{|\hat{x}_a^{(\ell-1)}| + 10^{-10}}
\label{eq:rel_change}
\end{equation}
which measures the relative update between two consecutive iterations. Following Section~\ref{sec:implementation}, convergence is declared when $\eta^{(\ell)} < \epsilon$ with $\epsilon = 10^{-6}$.

As shown in Fig.~\ref{fig:convergence}, both curves decrease rapidly from the order of $10^{-4}$ and fall below the threshold within about 6 iterations, well before reaching the preset upper limit $I_{\max}=20$. The iterative reweighting procedure is therefore stable for the tested drifted channels. The damped update in Eq.~\eqref{eq:damped_update} smooths successive estimates; the observed stabilization does not provide a general convergence guarantee.

\begin{figure}[htbp]
\centering
\includegraphics[width=\columnwidth]{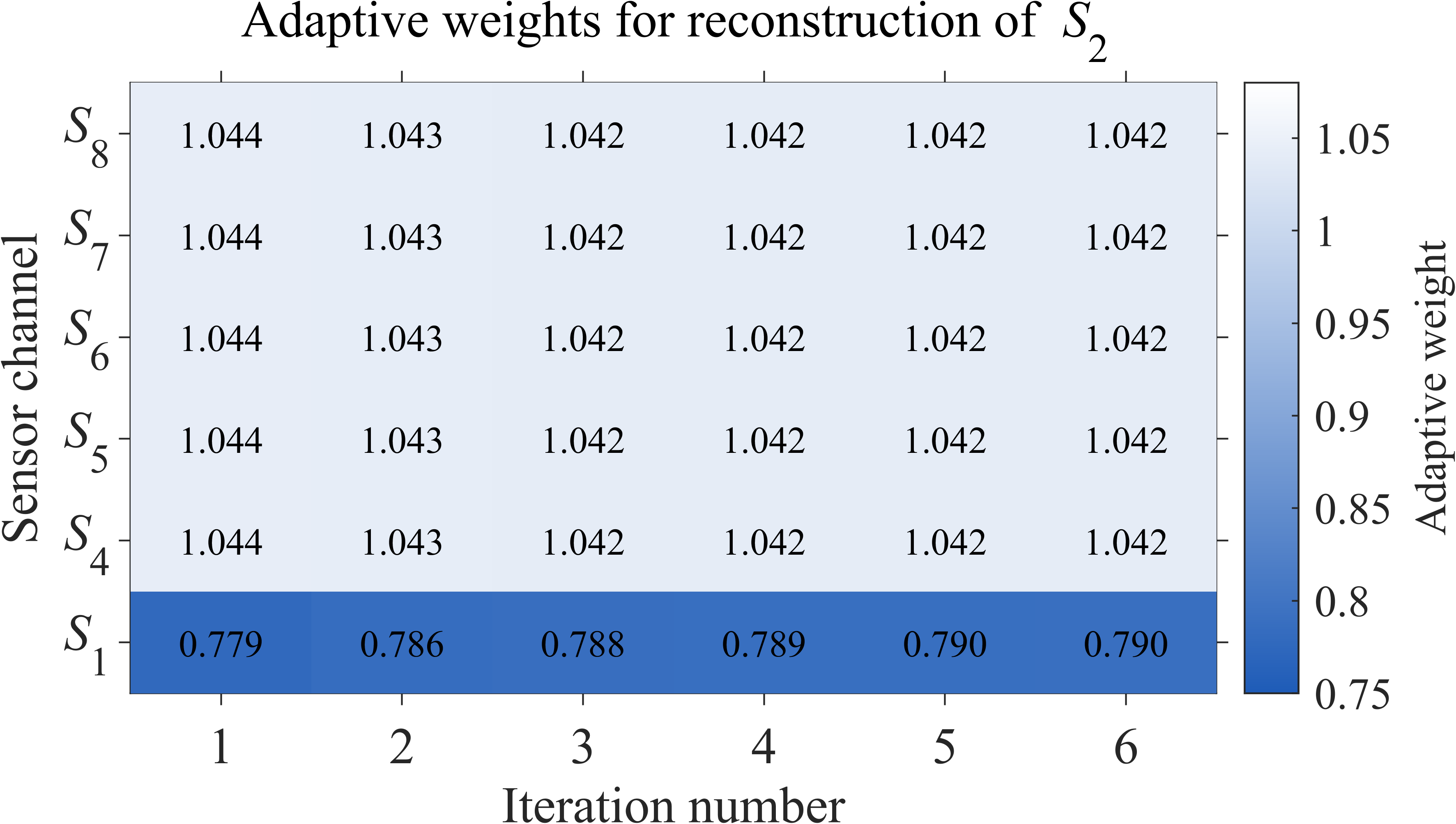}
\caption{Although the weights are initialized equally before iteration, the first plotted update already assigns a lower weight to $S_1$, while the other normal channels remain close to unity. Across subsequent iterations, $S_1$ remains down-weighted, indicating its relatively larger instantaneous residual contribution.}
\label{fig:adaptive_weights}
\end{figure}

Fig.~\ref{fig:adaptive_weights} presents the adaptive weights in heatmap form during the reconstruction of $S_2$. Since $S_2$ is the target channel to be reconstructed, it is excluded from the weighting process. In addition, $S_3$ has also been identified as a drifted channel and is therefore not used as a normal reference channel. Consequently, the heatmap only shows the weights assigned to the remaining normal channels involved in reconstructing $S_2$.

At the initial iteration, the normal channels are assigned comparable weights. As the iterations proceed, the weights are updated according to the channel residuals computed from Eq.~\eqref{eq:channel_residual}. Channels with smaller residuals retain weights close to or slightly above unity, indicating stronger contribution to the reconstruction. In contrast, channels with relatively larger residuals are down-weighted, but not completely discarded. This result reflects the intended role of the Huber weighting strategy: all available normal channels are still utilized, while the influence of less reliable instantaneous measurements is adaptively suppressed. The heatmap representation further highlights the small but systematic differences among channel weights, which are less distinguishable in a conventional line plot.

\begin{figure}[htbp]
\centering
\includegraphics[width=\columnwidth]{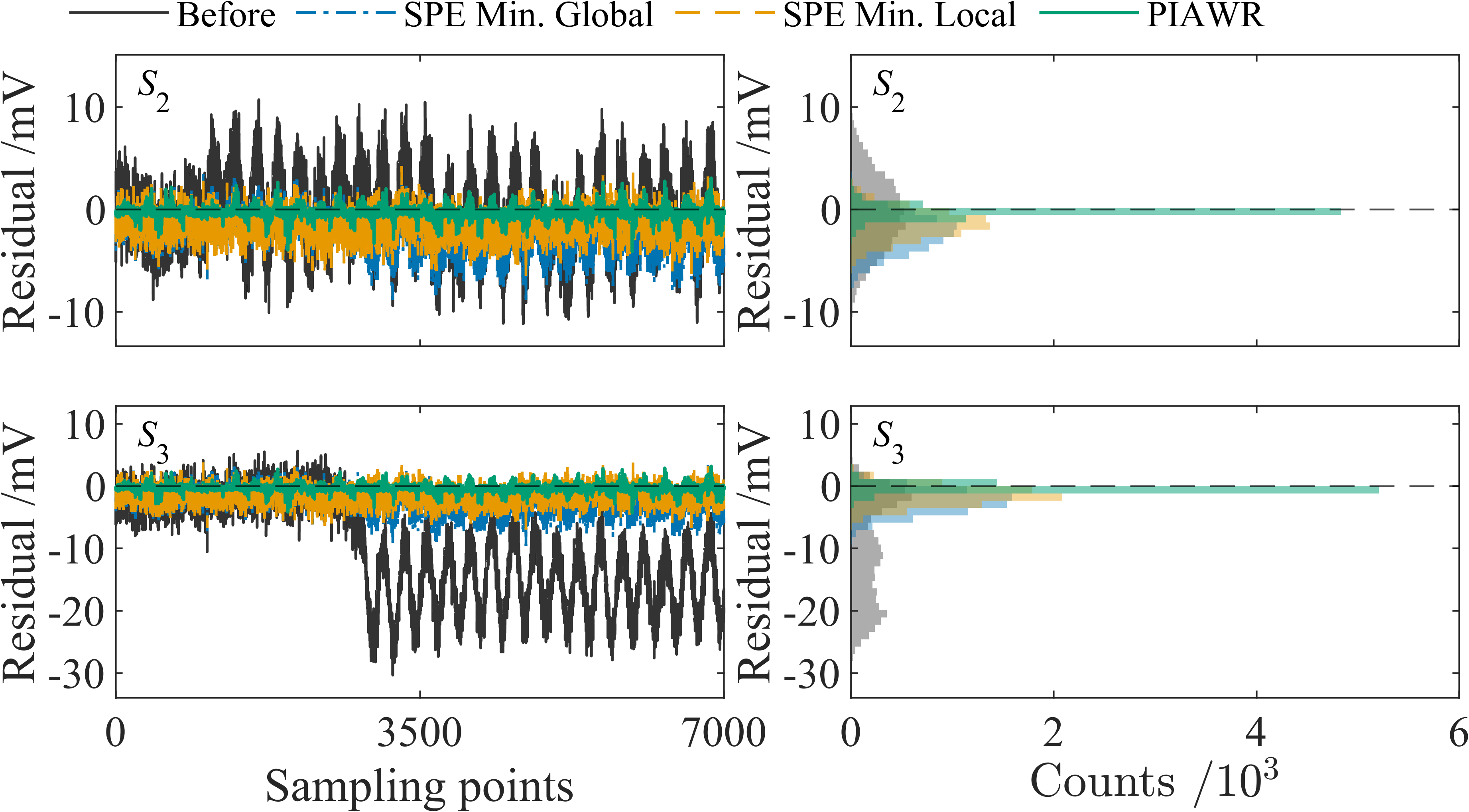}
\caption{Residual analysis for the drifted channels $S_2$ and $S_3$. Left column: residual time series with respect to the theoretical reference. Right column: corresponding residual histograms. PIAWR produces the narrowest and most nearly zero-centered residual distributions, while the local SPE-minimization leaves a visible residual bias for $S_3$.}
\label{fig:residual_detail}
\end{figure}

A detailed residual comparison for the two drifted channels is presented in Fig.~\ref{fig:residual_detail}. The left column shows the residual time series, defined as the reconstruction error relative to the theoretical reference, and the right column shows the corresponding histograms. Before reconstruction, both channels exhibit systematic residuals with non-zero means, reflecting the gain drift and DC offset introduced experimentally. The local SPE-minimization method reduces the residual magnitude but leaves a bias, particularly for $S_3$. In contrast, PIAWR yields residual distributions that are more concentrated around zero, with a smaller spread and fewer extreme deviations.

\subsection{Current-estimation improvement and component comparison}
\label{sec:current_accuracy}

Sensor error reconstruction is useful only if it improves the final current measurement. The corrected channel outputs are used to recalculate the measured current via Eq.~\eqref{eq:corrected_current}, and the estimation error is computed as the difference between the reconstructed current and the true current measured by the zero-flux reference sensor.

To evaluate the effect of the main reconstruction components, four cases are compared: (i)~no reconstruction, (ii)~global SPE-minimization using Eq.~\eqref{eq:global_spe}, (iii)~local SPE-minimization using Eq.~\eqref{eq:conventional_solution}, and (iv)~PIAWR. Case (ii)~$\to$~(iii) isolates the gain from the local-subset strategy enabled by the combinatorial drift-identification procedure in Section~\ref{sec:problem_formulation}, while case (iii)~$\to$~(iv) evaluates the combined additional gain introduced by the physics-informed regularization and adaptive weighting in Section~\ref{sec:proposed}.

\begin{figure}[htbp]
\centering
\includegraphics[width=\columnwidth]{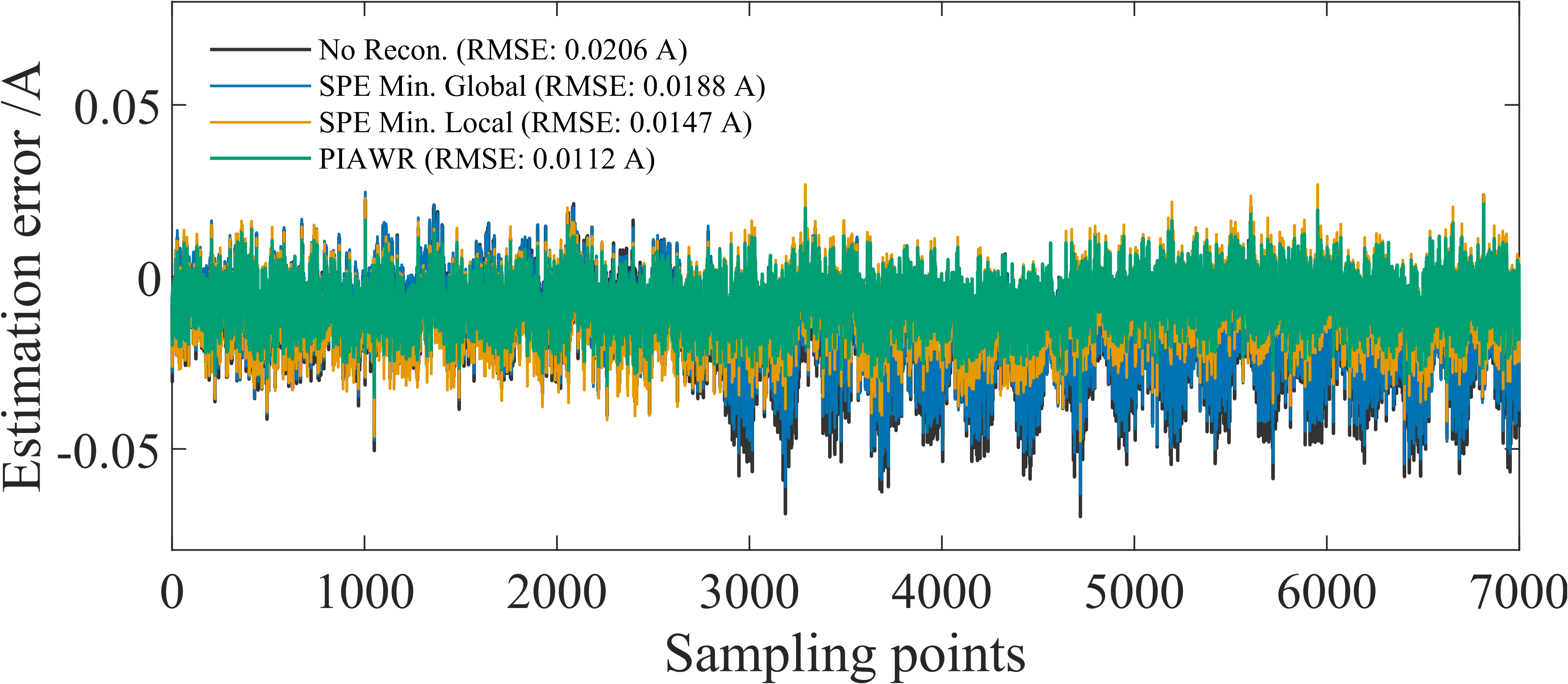}
\caption{Current-estimation error under the four approaches. The conventional global SPE-minimization provides only limited improvement due to subspace contamination by the other drifted channel. The local SPE-minimization variant reduces the error by restricting the reconstruction to identified healthy channels, and PIAWR further refines the result. The separate component effects are assessed in Section~\ref{sec:ablation}.}
\label{fig:current_4way}
\end{figure}

Fig.~\ref{fig:current_4way} compares the current-estimation errors under the four approaches. Before reconstruction, the error fluctuates within approximately $-0.07$\,A to $+0.02$\,A, with a systematic negative bias consistent with the gain reduction introduced in $S_2$ and $S_3$. The error profile also displays amplitude-dependent oscillations that correlate with the current waveform envelope, confirming that the drift errors are multiplicative rather than purely additive. The conventional global SPE-minimization yields only a minor reduction, because the reconstruction of each drifted channel implicitly relies on all other channels, including the other drifted one, which partially cancels the correction through subspace contamination. By restricting the reconstruction to the local subset of identified healthy channels, the local SPE-minimization variant reduces the error magnitude and suppresses most of the amplitude-dependent oscillations. Building on this local formulation, PIAWR further reduces the remaining systematic bias; the separate component effects are assessed in Section~\ref{sec:ablation}.

\begin{table}[htbp]
\centering
\caption{Current-estimation performance under two-channel drift}
\label{tab:current_performance}
\begin{minipage}{\columnwidth}
\small
\centering
\setlength{\tabcolsep}{3pt}
\begin{tabularx}{\linewidth}{@{}l*{3}{>{\centering\arraybackslash}X}@{}}
\toprule
Method & RMSE (A) & MAE (A) & RMSE reduction (\%) \\
\midrule
No reconstruction & 0.0206 & 0.01693 & --- \\
Global SPE-min. & 0.0188 & 0.01521 & 8.74 \\
Local SPE-min. & 0.0147 & 0.01225 & 28.63 \\
PIAWR & 0.0112 & 0.00934 & 45.76 \\
\bottomrule
\end{tabularx}
\end{minipage}
\end{table}

Table~\ref{tab:current_performance} presents the quantitative comparison. In the two-channel record, the current RMSE values are 0.0206\,A, 0.0188\,A, 0.0147\,A, and 0.0112\,A. The waveform comparison indicates that selecting healthy references removes much of the error propagated by the global reconstruction, and PIAWR further reduces the remaining bias. This comparison evaluates regularization and weighting jointly; their separate contributions are examined in Section~\ref{sec:ablation}.

The additional computation introduced by PIAWR remains limited because the update mainly involves low-dimensional local PCA projection and scalar iterative reconstruction. In the present implementation, the iteration number was bounded by \(I_{\max}=20\), and convergence was typically achieved within 6--15 iterations.

To examine the transition between the mild two-channel case and the severe five-channel case, an intermediate three-channel concurrent drift scenario was also tested, in which $S_1$, $S_2$, and $S_3$ were drifted while five channels remained healthy. The corresponding PIAWR and local SPE RMSEs are 0.00883\,A and 0.01295\,A, respectively. We use this result only as a supplementary check of the trend, because its behavior lies between the two cases analyzed in detail. The following five-channel case is more informative for testing whether the physical prior still helps when the healthy subset is small.

\subsection{Validation under five-channel concurrent drift}
\label{sec:five_ch_validation}

To evaluate the method under a more degraded condition, a third experiment is conducted in which five out of eight channels ($S_1$--$S_5$) are simultaneously drifted, leaving only three healthy channels ($S_6$, $S_7$, $S_8$). In this scenario, most of the array is compromised and the available measurement redundancy is limited.

Before reconstruction, the same combinatorial residual-identification procedure was applied to the five-channel drift dataset. The minimum-SPE reference pair was selected from the healthy subset, and the subsequent three-channel subset tests classified \(S_1\)--\(S_5\) as drifted channels and \(S_6\)--\(S_8\) as healthy channels. We therefore did not feed the known drifted-channel locations into the reconstruction stage, even though they were known from the controlled experiment.

\begin{figure}[htbp]
\centering
\includegraphics[width=\columnwidth]{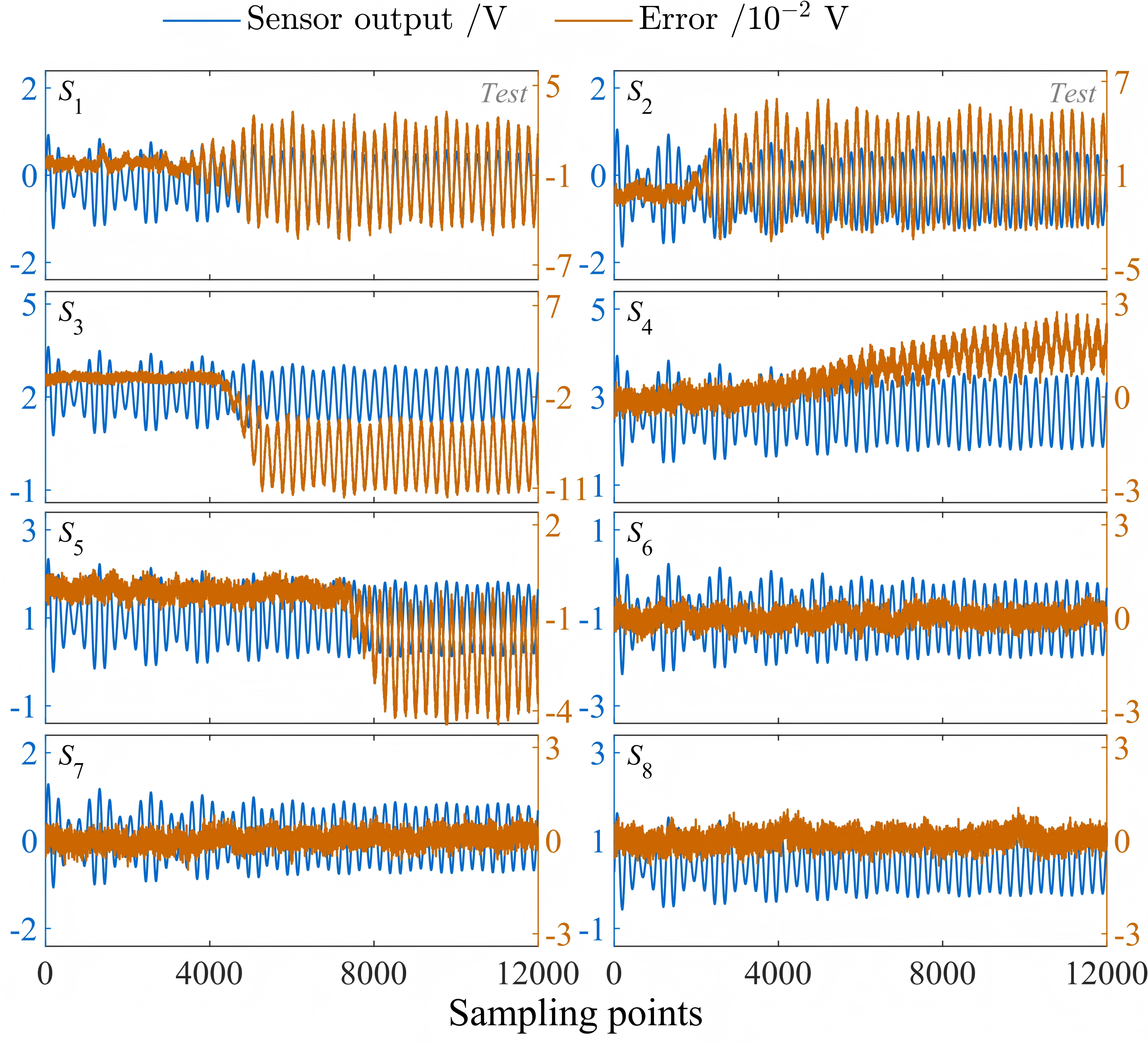}
\caption{Test outputs of all eight channels under five-channel concurrent drift ($S_1$--$S_5$ drifted). The left axis shows the measured output voltage and the right axis shows deviations from the calibrated reference values.}
\label{fig:five_ch_test}
\end{figure}

Fig.~\ref{fig:five_ch_test} presents the test data for all eight channels under this five-channel drift scenario. The error deviations of $S_1$--$S_5$ are substantially larger than in the previous two scenarios, with $S_3$ exhibiting the most severe drift, reaching approximately $-0.11$\,V in deviation amplitude. In contrast, the three remaining channels ($S_6$--$S_8$) maintain error deviations close to zero throughout the test period.

This scenario is difficult for conventional reconstruction methods for two different reasons. In the global SPE-minimization formulation (Eq.~\eqref{eq:global_spe}), the reconstruction of each drifted channel relies on all remaining seven channels, four of which may themselves be drifted. The healthy-trained residual model is evaluated using several corrupted reference observations, which can distort the global reconstruction. In the local SPE-minimization formulation (Eq.~\eqref{eq:conventional_solution}), only the three identified healthy channels are used for reconstruction. This avoids cross-contamination, but the statistical basis is then thin: three healthy channels provide limited redundancy for noise rejection and for constraining the local residual solution. This is the case in which the calibration term is expected to matter most. PIAWR uses the physics-informed regularization term $J_{\mathrm{reg}}$ in Eq.~\eqref{eq:scalar_objective_from_d} to anchor the reconstructed value to the physically calibrated prediction when the data-driven residual term alone is weakly constrained.

\begin{figure}[htbp]
\centering
\includegraphics[width=\columnwidth]{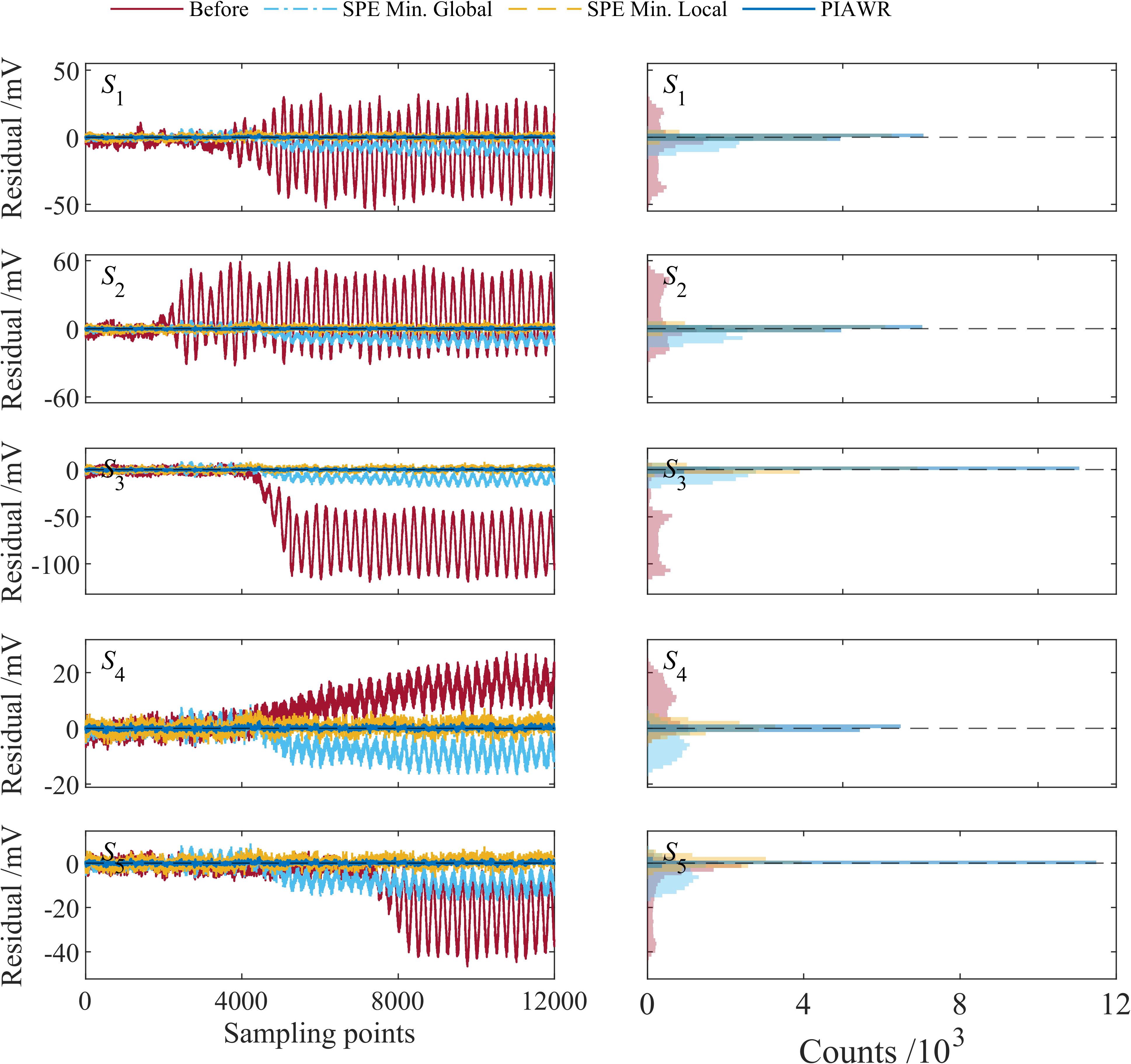}
\caption{Residual analysis for the five drifted channels $S_1$--$S_5$ under four reconstruction approaches. Left column: residual time series. Right column: corresponding histograms. The global SPE-minimization introduces additional distortion (e.g., $S_4$), the local variant reduces but does not eliminate the bias, and PIAWR produces the most concentrated zero-centered distributions.}
\label{fig:five_ch_residual}
\end{figure}

Fig.~\ref{fig:five_ch_residual} presents the channel-wise residual analysis under the four reconstruction approaches. For each of the five drifted channels, four residual curves are shown: before reconstruction (dark red), after global SPE-minimization (cyan), after local SPE-minimization (orange), and after PIAWR (blue). Before reconstruction, $S_1$--$S_3$ exhibit systematic residuals exceeding $\pm$50\,mV in magnitude, while $S_4$ and $S_5$ show moderate but non-negligible deviations. The global SPE-minimization reduces the residuals of some channels but introduces new distortions into others, most notably $S_4$, whose residual magnitude increases after global reconstruction. This behavior is consistent with error propagation caused by subspace contamination. The local SPE-minimization reduces the residual magnitudes for all five channels, but visible biases remain, particularly for $S_1$ and $S_3$. The corresponding histograms reveal broad, asymmetric distributions with non-zero means. In contrast, PIAWR produces the narrowest and most symmetric residual distributions, with all five channels concentrated around zero.

\begin{figure}[htbp]
\centering
\includegraphics[width=\columnwidth]{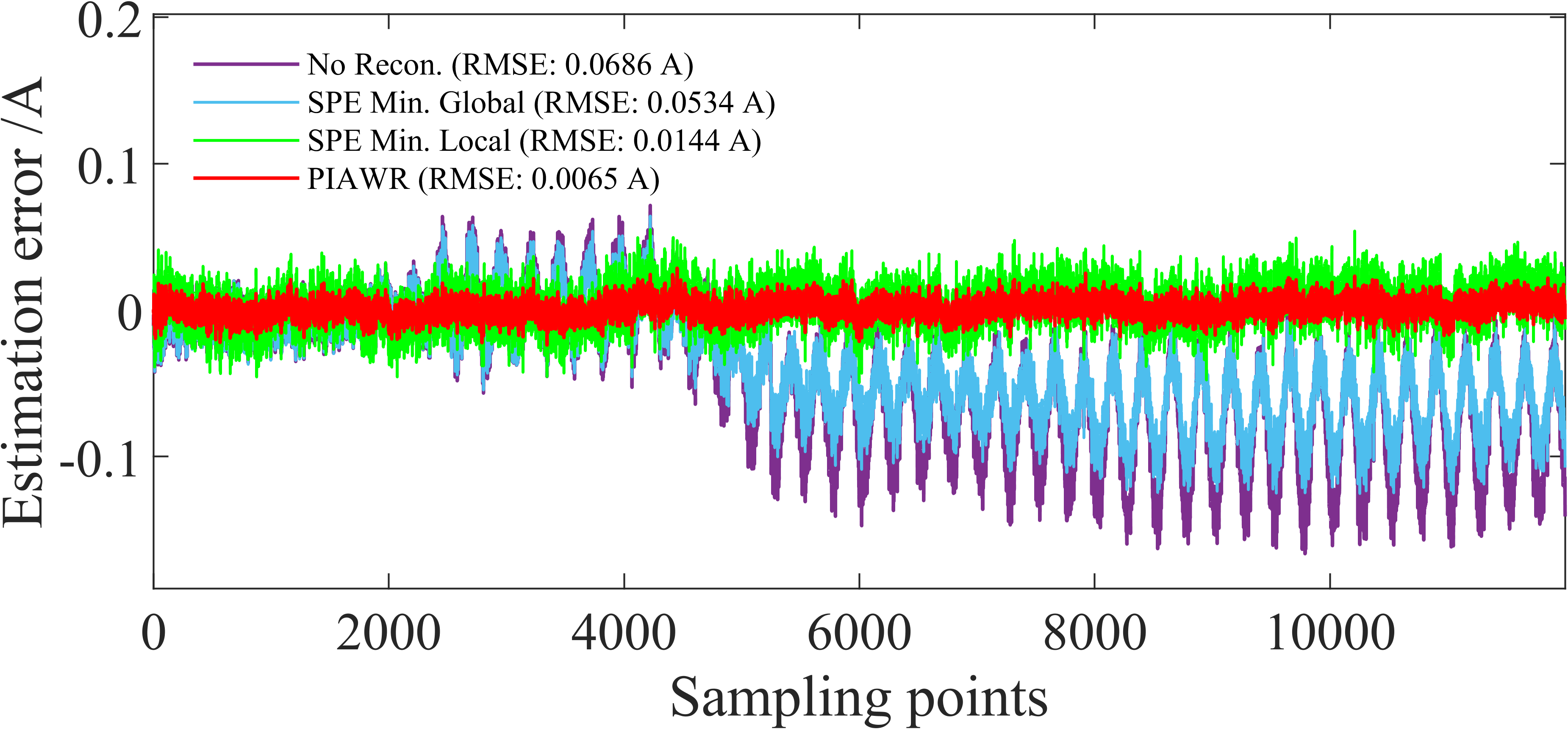}
\caption{Current-estimation error under the four approaches for the five-channel drift scenario. PIAWR achieves the smallest error magnitude despite having only three healthy channels available.}
\label{fig:five_ch_current}
\end{figure}

Fig.~\ref{fig:five_ch_current} compares the current-estimation errors. The uncorrected error fluctuates within approximately $-0.15$\,A to $+0.05$\,A with a strong negative bias. The global SPE-minimization provides a partial reduction but retains large oscillatory errors due to subspace contamination. The local SPE-minimization removes most of the systematic bias but leaves residual oscillations, reflecting the limited noise rejection capability of a three-channel reconstruction basis. PIAWR gives the smallest error magnitude and suppresses both the bias and the oscillatory components.

\begin{table}[htbp]
\centering
\caption{Current-estimation performance under five-channel concurrent drift}
\label{tab:five_ch_performance}
\begin{minipage}{\columnwidth}
\small
\centering
\setlength{\tabcolsep}{3pt}
\begin{tabularx}{\linewidth}{@{}l*{3}{>{\centering\arraybackslash}X}@{}}
\toprule
Method & RMSE (A) & MAE (A) & RMSE reduction (\%) \\
\midrule
No reconstruction & 0.0686 & 0.05322 & --- \\
Global SPE-min. & 0.05342 & 0.0433 & 22.13 \\
Local SPE-min. & 0.01435 & 0.01148 & 79.08 \\
PIAWR & 0.0065 & 0.00515 & 90.52 \\
\bottomrule
\end{tabularx}
\end{minipage}
\end{table}

Table~\ref{tab:five_ch_performance} presents the quantitative comparison. The current RMSE values for no reconstruction, global SPE minimization, local SPE minimization, and PIAWR are 0.0686\,A, 0.05342\,A, 0.01435\,A, and 0.0065\,A, respectively. The record shows successful reconstruction with three remaining healthy channels. Section~\ref{sec:identifiability} examines how this depends on the number of drifted channels, and Section~\ref{sec:ablation} separates the effects of regularization and weighting.

The channel-response changes in this work were introduced by adjusting the signal-conditioning resistors. This makes the experiments repeatable, but it does not reproduce long-term aging mechanisms of TMR elements such as thermally induced sensitivity degradation, package stress and mechanical deformation. Reconstruction also depends on identifying enough healthy channels: if the reference pair is misidentified or too few healthy channels remain, the calibration prior cannot restore an accurate estimate.

\subsection{Identifiability boundary}
\label{sec:identifiability}

The identification and reconstruction stages have different requirements. The combinatorial identification scheme first needs a reference pair that is genuinely healthy. Thus, for the eight-channel array, $N-K\geq2$ is a necessary structural condition for that premise to hold, where $K$ is the number of drifted channels. Existence of a healthy pair does not guarantee that the minimum-SPE search selects it: two channels with correlated drift can remain mutually consistent. After identification, the local reconstruction additionally requires informative healthy-channel observations, an applicable calibration model, and a usable residual subspace. Positive regularization makes the fixed-weight scalar update well defined, but cannot make incorrect reference information accurate.

\begin{figure}[!htbp]
\centering
\includegraphics[width=\columnwidth]{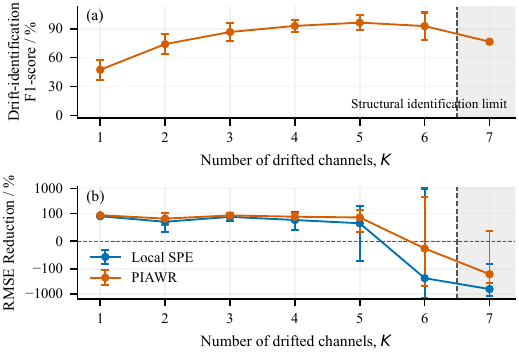}
\caption{Identifiability boundary in the semi-synthetic channel-count test. (a) Drift-identification F1-score. (b) Current RMSE reduction for local SPE minimization and PIAWR. Points and error bars show means and sample standard deviations across channel combinations and perturbation realizations. The dashed boundary separates $K\leq6$ from $K=7$, where a genuinely healthy reference pair cannot exist. The symmetric-logarithmic vertical scale in (b) retains negative reductions and large failure cases.}
\label{fig:identifiability_boundary}
\end{figure}

Figure~\ref{fig:identifiability_boundary} evaluates the effect of $K$ in a semi-synthetic channel-count stress test. A healthy model is fitted to the first 600 of 1000 available training samples, and samples 801--1000 provide the held-out waveform; the intervening 200 samples are unused. Calibrated voltages are generated from the held-out current. Gain drift is applied to the centered channel response, with independently chosen signs and factors between 0.75 and 1.25 times a nominal 10\% change. Independent Gaussian noise is scaled by each channel's training-residual standard deviation. All $\binom{8}{K}$ channel combinations are examined with three paired perturbation realizations per combination. The stress-test detector uses the inferred mask rather than the injected labels. Its implementation combines a three-channel SPE exceedance rule with a calibrated mean-deviation flag. These additional settings and the reference-assisted physical prediction make this a conditional stress test, rather than a separate validation of reference-free operation.

Identification is summarized by
\begin{equation}
F_1=\frac{2\,\mathrm{TP}}{2\,\mathrm{TP}+\mathrm{FP}+\mathrm{FN}},
\label{eq:f1_boundary}
\end{equation}
where TP, FP, and FN count correctly identified drifted channels, false alarms, and missed drifted channels. The correction metric is
\begin{equation}
R_{\mathrm{RMSE}}=100\frac{E_{\mathrm{raw}}-E_{\mathrm{corr}}}{E_{\mathrm{raw}}},
\label{eq:rmse_reduction}
\end{equation}
where both RMSEs refer to the same evaluation samples and target current. A negative value means that correction increases the error. The metric is undefined if $E_{\mathrm{raw}}=0$.

The results show why identification F1 and corrected-current error must be assessed together. The mean correction benefit deteriorates markedly at $K=6$, even though two healthy channels still exist, and becomes negative in the displayed stress test. At $K=7$, only one healthy channel remains, so every selected pair contains a drifted channel. A nonzero F1-score in this case does not certify a trustworthy pair or an accurate reconstructed current. For $K=8$, no healthy anchor remains and the method cannot distinguish arbitrary channel drift from a change in the underlying current without additional information. Such operation is outside the method's supported assumptions. The five-channel hardware record in Section~\ref{sec:five_ch_validation} provides evidence for one successful three-healthy-channel case, not a universal minimum sufficient channel count.

The boundary in Fig.~\ref{fig:identifiability_boundary} is a channel-count boundary under the stated perturbations. It does not determine the smallest detectable drift amplitude or a universal tolerable noise level. Small channel drifts can fall below the residual threshold; increased noise or calibration mismatch can create false alarms and cause a wrong pair to be selected. Section~\ref{sec:detection_boundary} quantifies a separate single-channel amplitude--noise boundary using empirical detection probability, drift-free false alarms and corrected-current RMSE. A fixed $\lambda$ cannot remove a detection failure, since reconstruction inherits the selected reference set.

An asymmetric external magnetic disturbance can also change the interchannel relation and be flagged as drift. SPE is a consistency statistic, not a physical diagnosis of the cause of a deviation. Disturbances shared by all channels in a way consistent with the learned current response can instead escape detection. Section~\ref{sec:external_disturbance} examines this failure mode in a measured-data-based simulation and evaluates a first-spatial-harmonic safeguard. The safeguard changes the fusion rule and suspends reconstruction. Installation-position errors and array-to-conductor tilt can similarly change the channel sensitivities. Fixed errors present during calibration may be absorbed locally into the fitted coefficients, but movement after calibration invalidates that assumption. Installation-geometry changes and month-scale thermal or aging stability remain outside the present validation.

\subsection{Ablation study}
\label{sec:ablation}

\subsubsection{Ablation on the measured records}
\label{sec:ablation_measured}

\begin{figure}[!htbp]
\centering
\includegraphics[width=\columnwidth]{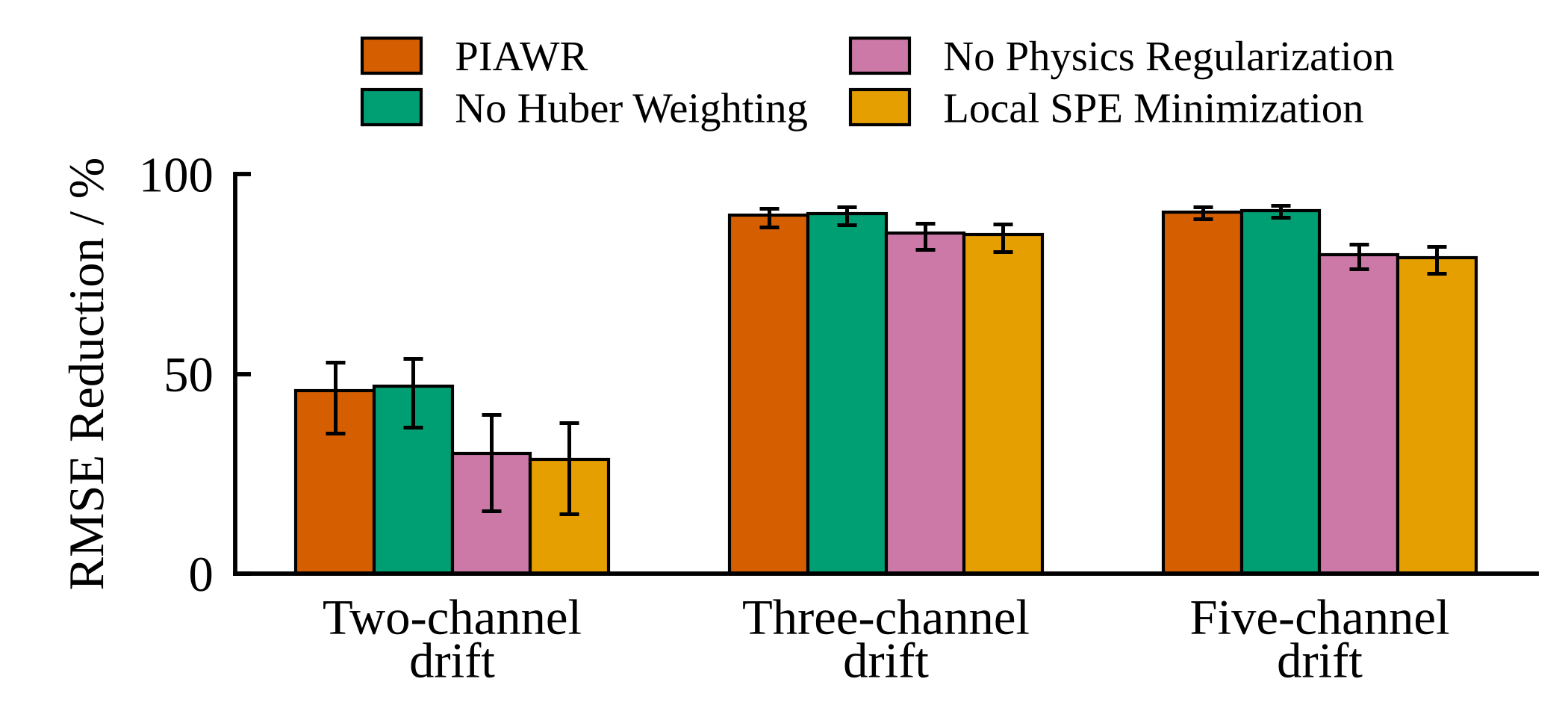}
\caption{Ablation of physics regularization and Huber-rule weighting under two-, three-, and five-channel drift. Larger RMSE reduction indicates a greater improvement relative to the uncorrected record. Bars summarize ten contiguous blocks and error bars denote their sample standard deviations. Full PIAWR and the no-Huber variant are close, whereas removing regularization produces a larger loss of correction benefit.}
\label{fig:ablation}
\end{figure}

Figure~\ref{fig:ablation} compares four configurations under two-, three-, and five-channel drift: full PIAWR; PIAWR without Huber weighting, with $\mathbf{W}=\mathbf{I}$; PIAWR without physics regularization, with $\lambda=0$; and local SPE minimization, which omits both additions. The comparisons isolate reconstruction components for each evaluated reference set. They do not measure the benefit of drift identification independently. These reconstruction comparisons and the end-to-end identification stress test in Section~\ref{sec:identifiability} evaluate different parts of the procedure.

For the block summaries, each condition uses the whole-record uncorrected current RMSE $B_s$ as a common denominator. The reduction for method $m$ in block $b$ is
\begin{equation}
R_{s,m,b}=100\frac{B_s-E_{s,m,b}}{B_s}.
\label{eq:ablation_block_metric}
\end{equation}
This differs from recomputing the denominator independently in each block. The ablation results use ten contiguous blocks; their sample standard deviations describe variation within the recorded waveform, not uncertainty across independent hardware experiments. Table~\ref{tab:ablation} reports the five-channel ablation results. Its percentage reductions are calculated from the displayed RMSE values using the same uncorrected baseline of 68.6\,mA as Table~\ref{tab:five_ch_performance}. Differences in the reference-current source, offsets, fusion rule, and normalization prevent direct comparison of bar heights across protocols.

Removing calibration regularization decreases the RMSE reduction in all three displayed conditions. The no-regularization results are close to local SPE minimization, indicating that adaptive weighting alone does not reproduce the benefit of the calibration anchor. In contrast, removing Huber weighting changes the RMSE only slightly; the no-Huber bars are close to, and slightly above, the full-method bars. The evidence therefore attributes the main observed gain to calibration regularization. In these records, however, the drift is confined to the identified channels, which the weighting does not act on, and the reference channels carry only ordinary measurement noise. The condition targeted by the weighting is therefore absent, and it is examined separately in Section~\ref{sec:huber_contamination}.

The weighting rule remains a mechanism for changing the relative influence of nominally healthy channels, but a smaller assigned weight is not itself evidence of a more accurate final current. Its usefulness depends on the location and type of contamination, the calibration prior, the candidate-selection rule, and the current-fusion step. In the target-channel Gaussian-noise test of Section~\ref{sec:baseline_comparison}, the noisy observation is excluded from the healthy reconstruction basis, so that test does not exercise Huber weighting.

\begin{table}[htbp]
\centering
\caption{Component-wise ablation results under five-channel drift}
\label{tab:ablation}
\begin{minipage}{\columnwidth}\small
\centering
\setlength{\tabcolsep}{3pt}
\begin{tabularx}{\linewidth}{@{}l*{2}{>{\centering\arraybackslash}X}@{}}
\toprule
Method & RMSE (mA) & RMSE reduction (\%) \\
\midrule
No reconstruction & 68.6 & --- \\
PIAWR & 6.50 & 90.52 \\
No Huber weighting & 6.22 & 90.93 \\
No physics regularization & 14.35 & 79.08 \\
Local SPE minimization & 14.35 & 79.08 \\
\bottomrule
\end{tabularx}
\end{minipage}
\end{table}

\subsubsection{Huber weighting under contaminated reference channels}
\label{sec:huber_contamination}

Because the Huber rule acts only on the channels treated as healthy, its effect cannot be observed when these channels are clean, as in the measured records above. Its role was therefore examined by contaminating one reference channel of the measured two- and three-channel records in three ways: (i) a missed detection, in which the drifted channel $S_1$ of the three-channel record was treated as healthy; (ii) drift developing after identification, in which a gain ramp from 0 to 5\% was applied over the second half of the record to a channel kept in the healthy set ($S_1$ in the two-channel record and $S_4$ in the three-channel record); and (iii) a transient fault, in which a 100\,mV offset was applied to the same channel for 20\% of the record. The drift mask was kept fixed, so that only the reconstruction step differed, and PIAWR with and without Huber weighting was evaluated for $\lambda$ from 0 to 10. The calibration prior was computed from the channels treated as healthy, as in Eq.~\eqref{eq:theoretical_value}, and was therefore also exposed to the contamination.

\begin{figure}[!htbp]
\centering
\includegraphics[width=\columnwidth]{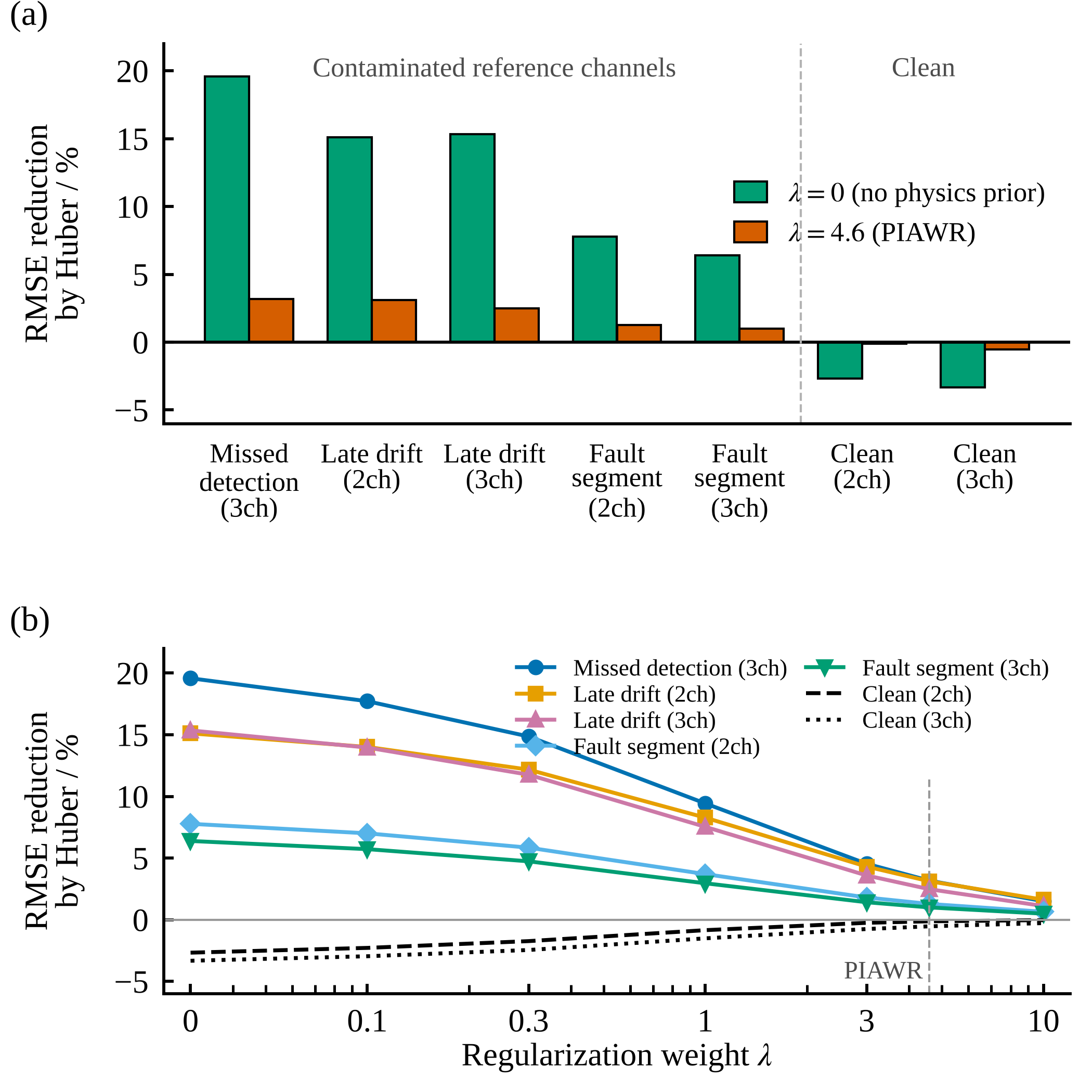}
\caption{Effect of Huber weighting under contaminated reference channels. (a) RMSE reduction obtained by adding Huber weighting, without the physical prior ($\lambda=0$) and with the selected $\lambda=4.6$, for a missed detection, drift developing after identification, a transient fault and clean reference channels in the two-channel (2ch) and three-channel (3ch) records. (b) The same reduction versus $\lambda$; the dashed vertical line marks $\lambda=4.6$. Positive values indicate that the weighting reduces the current RMSE.}
\label{fig:huber_supplement}
\end{figure}

Without the physical prior ($\lambda=0$, i.e., local SPE minimization with and without the weighting), Huber weighting reduced the current RMSE by 19.6\% for the missed detection (from 34.3 to 27.6\,mA), by 15.1\% and 15.3\% for drift developing after identification (from 19.3 to 16.4\,mA and from 21.5 to 18.2\,mA), and by 7.8\% and 6.4\% for the transient fault (Fig.~\ref{fig:huber_supplement}(a)). With clean reference channels, it increased the RMSE by 2.7--3.3\%, which reflects the efficiency cost of down-weighting channels that show only ordinary residual fluctuations. As $\lambda$ increased, the benefit decreased monotonically, to 3--9\% at $\lambda=1$ and 1--3\% at $\lambda=4.6$, while the cost with clean references fell to 0.1--0.5\% (Fig.~\ref{fig:huber_supplement}(b)). At $\lambda=4.6$, the prior term accounts for about 80\% of the reconstructed value, so the weighting acts only on the remaining data-driven part. The prior also limits the influence of a single contaminated reference by itself, because Eq.~\eqref{eq:theoretical_value} averages the calibrated current estimates of all reference channels. In the five-channel record, where only three channels remain healthy, the median-based residual scale could not isolate a contaminated channel, and the weighting gave no improvement.

These results define the role of the Huber weighting. It is a safeguard against contaminated reference channels---missed detections, drift developing after identification and transient faults---rather than a source of accuracy gain when the reference channels are clean. The safeguard is most effective when the physical prior is weak or unavailable, for example when the calibration is not trusted and a small $\lambda$ is used, and it requires more reference channels than the three available in the five-channel record; it was effective with five and six. At the selected $\lambda=4.6$, the prior provides the dominant robustness: the weighting reduced the RMSE by 1--3\% in the contaminated cases and changed it by 0.1--0.5\% in the clean two- and three-channel records, whereas in the clean five-channel record it increased the RMSE from 6.22 to 6.50\,mA (Table~\ref{tab:ablation}). The weights do not enter the prior in Eq.~\eqref{eq:theoretical_value}; applying them there is a possible refinement that was not evaluated. These tests contaminate one reference channel at a time in measured records with a fixed drift mask.

\subsection{Comparison with baseline methods}
\label{sec:baseline_comparison}

\begin{figure}[!htbp]
\centering
\includegraphics[width=\columnwidth]{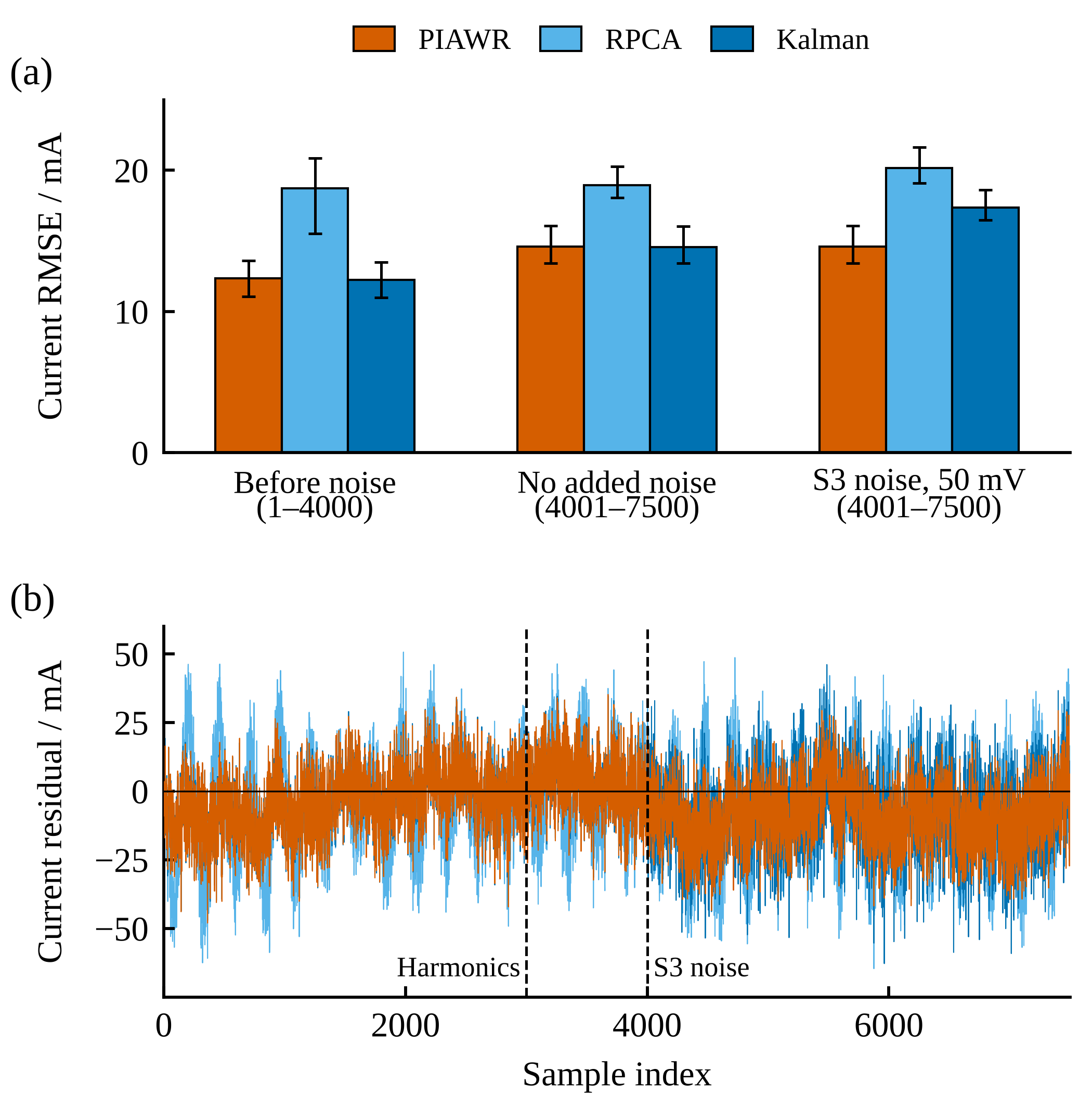}
\caption{Additional Gaussian-noise comparison. (a) Current RMSE before noise, for the paired post-onset control without added noise, and with 50\,mV-standard-deviation Gaussian noise added to $S_3$. (b) Time-domain current residuals; dashed lines identify the waveform-harmonic change and the subsequent $S_3$ noise onset. The harmonic change is part of the input waveform and does not represent frequency-domain calibration or correction. Error bars indicate 95\% confidence intervals obtained by a moving-block bootstrap of the test record (block length 500 samples, 2000 resamples).}
\label{fig:baseline_gaussian}
\par\vspace{6pt}
\begin{minipage}{\columnwidth}
\captionof{table}{Baseline performance under two- and five-channel drift}
\label{tab:baseline}
\begin{minipage}{\columnwidth}
\footnotesize
\setlength{\tabcolsep}{2.5pt}
\centering
\begin{tabularx}{\linewidth}{@{}l*{3}{>{\centering\arraybackslash}X}@{}}
\toprule
Method & RMSE (mA) & MAE (mA) & RMSE reduction (\%) \\
\midrule
\multicolumn{4}{@{}l}{Two-channel drift} \\
No reconstruction & 20.6 & 16.93 & --- \\
PIAWR & 11.2 & 9.34 & 45.76 \\
RPCA & 15.6 & 12.81 & 24.57 \\
Kalman & 10.4 & 8.65 & 49.47 \\
\midrule
\multicolumn{4}{@{}l}{Five-channel drift} \\
No reconstruction & 68.6 & 53.22 & --- \\
PIAWR & 6.5 & 5.15 & 90.52 \\
RPCA & 74.44 & 59.15 & $-8.51$ \\
Kalman & 5.75 & 4.59 & 91.62 \\
\bottomrule
\end{tabularx}
\par\smallskip\raggedright\noindent Reductions refer to the uncorrected result for the same record.

\end{minipage}
\end{minipage}
\end{figure}

The comparisons include Robust PCA (RPCA) and Kalman-filter-based self-calibration. The RPCA baseline uses a low-rank plus sparse decomposition of the multichannel observations, with the low-rank component providing corrected channel outputs. The Kalman implementation represents channel gain error and additive bias by evolving states, with a calibrated current prediction supplying the observation relation. Table~\ref{tab:baseline} presents a unified comparison of PIAWR, RPCA, and Kalman under two- and five-channel drift. The additional Gaussian-noise experiment uses the separate comparison protocol described below.

\begin{figure}[!t]
\centering
\includegraphics[width=\columnwidth]{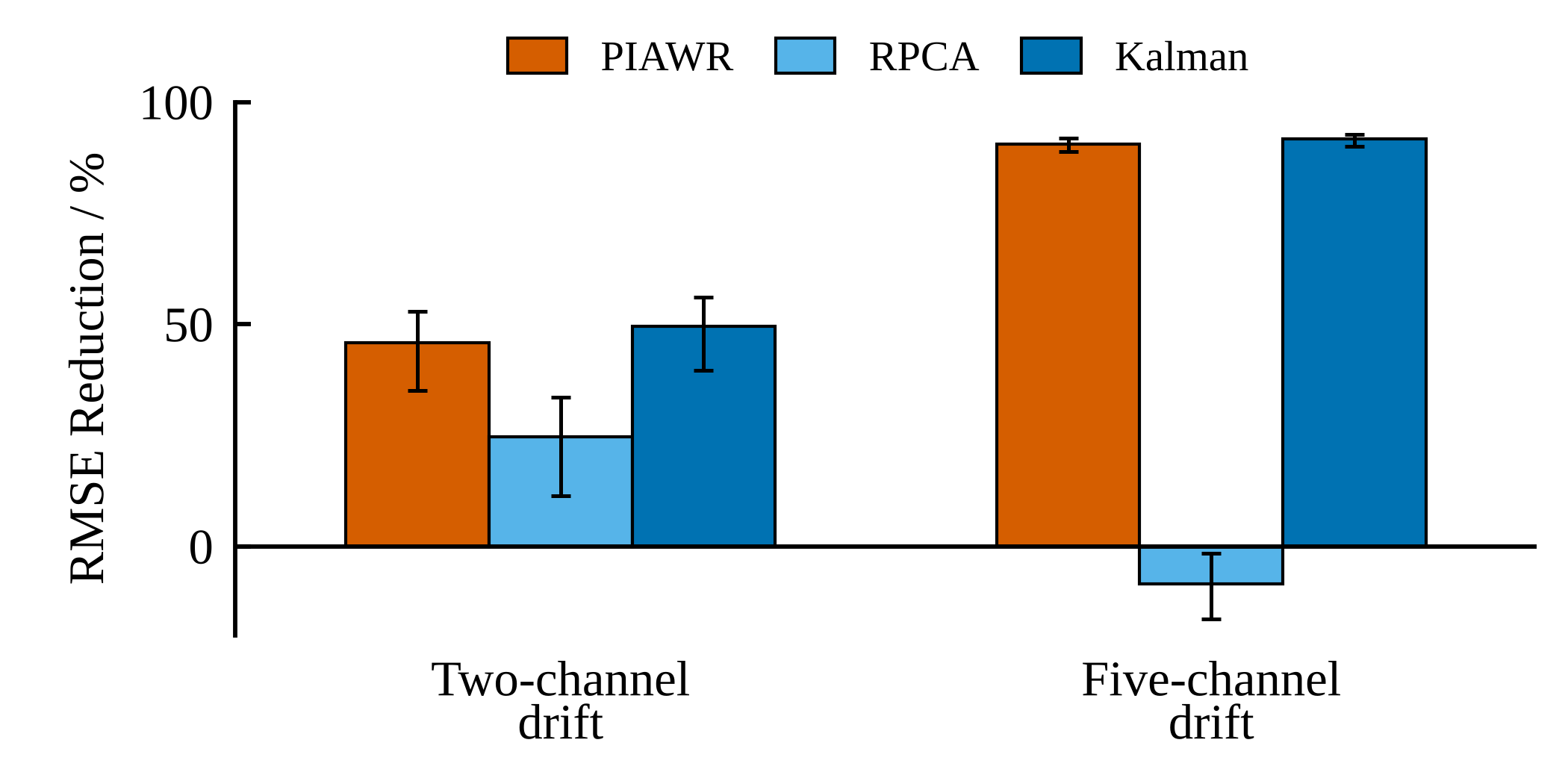}
\caption{Comparison of PIAWR, RPCA, and Kalman self-calibration on the original two- and five-channel drift datasets. The vertical axis is current RMSE reduction relative to the uncorrected result within each condition. PIAWR and Kalman have similar performance. Negative RPCA reduction in the five-channel condition indicates a larger error after correction. Error bars indicate 95\% confidence intervals obtained by a moving-block bootstrap of the test record (block length 500 samples, 2000 resamples).}
\label{fig:baseline_original}
\end{figure}

Figure~\ref{fig:baseline_original} compares the methods on the original two- and five-channel drift datasets. Table~\ref{tab:baseline} reports the consolidated two- and five-channel results. Under two-channel drift, the current RMSEs of PIAWR, RPCA, and Kalman are 11.2, 15.6, and 10.4\,mA, respectively, with corresponding reductions of 45.76\%, 24.57\%, and 49.47\%. Under five-channel drift, their RMSEs are 6.5, 74.44, and 5.75\,mA, with reductions of 90.52\%, $-8.51$\%, and 91.62\%. Kalman therefore has a slightly lower RMSE than PIAWR in these two records; these results do not establish an accuracy advantage for PIAWR. RPCA gives a smaller reduction in the two-channel case and increases the error in the five-channel case. Persistent multi-channel drift departs from the entrywise sparse corruption model assumed by RPCA.

To examine a condition not separated by those original records, an additional paired semi-synthetic experiment increases the noise in one abnormal channel. The retained record has 7500 samples. In the noise case, zero-mean independent Gaussian voltage noise with a standard deviation of 50\,mV is added to $S_3$ from sample 4001 onward, while the healthy-channel observations and evaluation reference remain unchanged. The paired control uses samples 4001--7500 of the same record without the additional $S_3$ noise. The first 4000 samples provide a pre-noise comparison. Comparing the paired post-onset segments avoids attributing a difference in the underlying waveform segment to the added noise. The noise realization uses the random seed 20261011.

In this additional test, automatic detection gives the abnormal set $\{S_1,S_2,S_3,S_8\}$ and the healthy set $\{S_4,S_5,S_6,S_7\}$ in both paired cases. The PIAWR and Kalman implementations use the same healthy-channel-derived current prediction; the evaluation reference is not supplied to their inference routines. Calibration and the training-derived Kalman noise-covariance settings are retained, and PIAWR uses the offline-selected fixed value $\lambda=4.552$ (approximately 4.6). This benchmark uses sensitivity-weighted least-squares fusion of the corrected channel voltages,
\begin{equation}
\hat{i}_{\mathrm{LS}}(t)=
\frac{\sum_{k=1}^{N}\xi_k\,[\hat{u}_k(t)-b_k]}{\sum_{k=1}^{N}\xi_k^2},
\label{eq:benchmark_fusion}
\end{equation}
shared by the compared implementations. It is reported separately from the equal-weight fusion in Eq.~\eqref{eq:corrected_current}; absolute errors from the two protocols should not be interchanged. Whole-record channel identification and initialization from the first 200 retained test samples make the Kalman comparison an offline benchmark, not a demonstrated online response time.

Figure~\ref{fig:baseline_gaussian}(a) shows comparable PIAWR and Kalman performance before the added noise and in the paired control. With the extra Gaussian noise, the tested Kalman implementation has a larger current RMSE, whereas the PIAWR result remains essentially unchanged. Over samples 4001--7500, their current RMSEs are 14.604\,mA and 17.357\,mA; the RPCA RMSE is 20.173\,mA. The PIAWR reduction relative to Kalman is 15.86\%, calculated using Kalman RMSE as the denominator. This percentage is a different metric from reduction relative to uncorrected data in Fig.~\ref{fig:baseline_original}.

The observed difference is consistent with the information used by the methods. Once $S_3$ has been excluded from the reference set, PIAWR reconstructs its output from the healthy channels and does not directly propagate its new noise into that reconstructed value. The evaluated Kalman update continues to use the noisy target observation with the retained covariance settings. PIAWR therefore has the lower error in this target-noise condition. The benefit comes from excluding the target observation, which local SPE reconstruction shares, and is not specific to Huber weighting.

Figure~\ref{fig:baseline_gaussian}(b) plots sample-by-sample current errors. Although harmonics are present in the input waveform, all reported performance metrics concern the time-domain current sequence; phase errors at the fundamental are treated in Section~\ref{sec:phase_drift}. The additional test uses a single record and a single noise realization.

\begin{figure}[!htbp]
\centering
\includegraphics[width=\columnwidth]{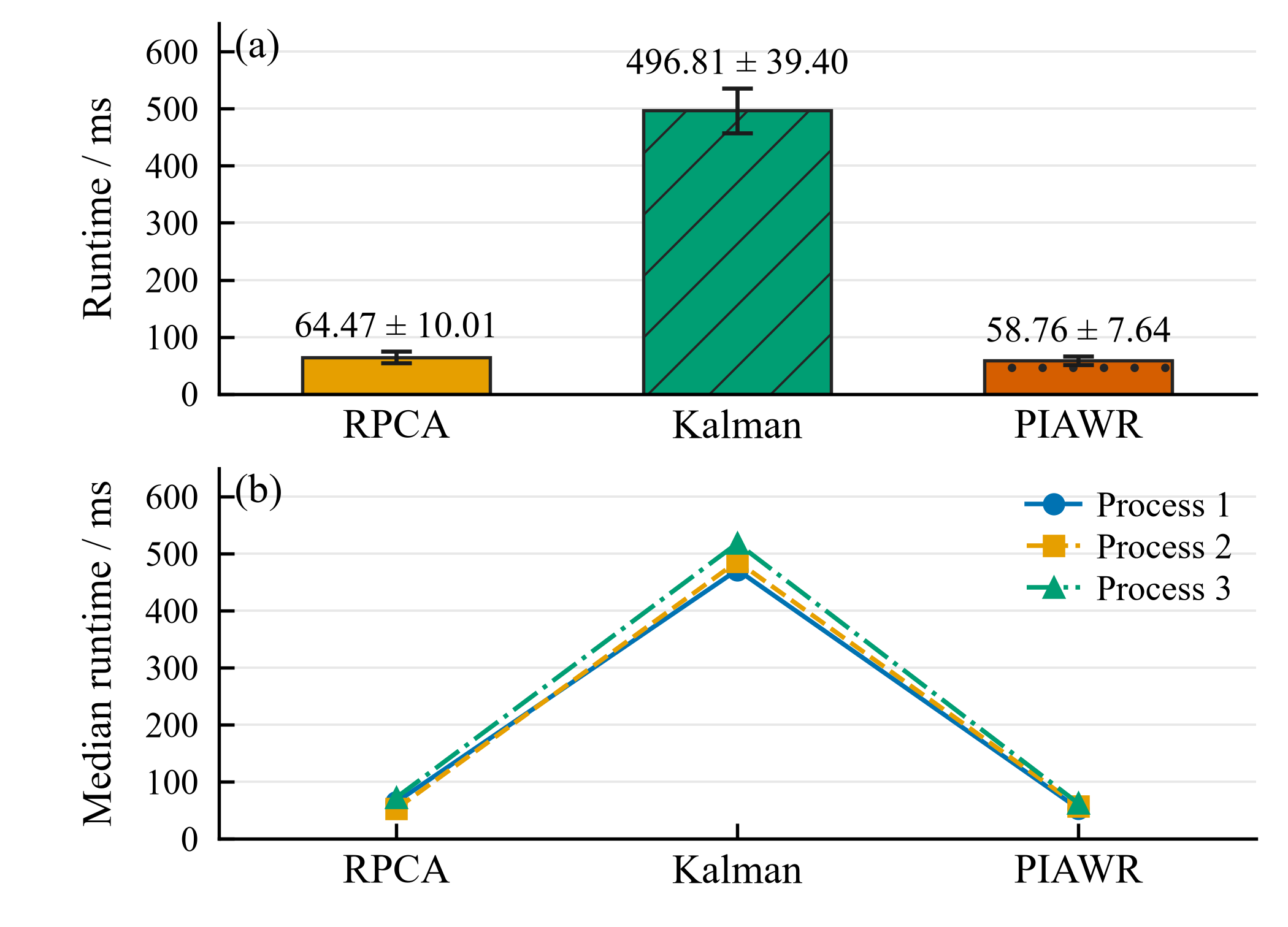}
\caption{Runtime comparison of RPCA, Kalman self-calibration, and PIAWR on the 7500-sample eight-channel test sequence. (a) Mean and standard deviation over 60 timed runs per method. (b) Median runtime of the 20 timed runs in each of three independent processes.}
\label{fig:runtime}
\end{figure}

The computational cost of the three implementations was also evaluated, as shown in Fig.~\ref{fig:runtime}. The tests were run on an Intel Core i9-13980HX processor under Windows 11 with Python 3.12.14 and NumPy 2.3.5. Each run processed the 7500-sample test sequence of the eight-sensor array, and the training sequence contained 1250 samples. The three methods shared the same standardization, abnormal-channel set, and current-fusion formula. The timed section included each method's internal model computation, signal reconstruction, existing internal diagnostics, and current inversion; file reading, common preprocessing, anomaly detection, prior construction, and plotting were excluded. The linear-algebra library was restricted to a single thread. In three sequentially launched independent processes, each method was warmed up three times and then timed over 20 runs, giving 60 valid timings per method. The execution order was rotated randomly, and no outlying timings were removed. The mean runtimes of RPCA, Kalman, and PIAWR were 64.472\,$\pm$\,10.008, 496.806\,$\pm$\,39.396, and 58.756\,$\pm$\,7.640\,ms (mean\,$\pm$\,standard deviation), and the corresponding medians were 64.685, 488.615, and 57.176\,ms. Based on the medians, PIAWR reduced the runtime by 11.61\% relative to RPCA and by 88.30\% relative to Kalman, corresponding to speedup ratios of 1.13 and 8.55. PIAWR was faster than Kalman in 60 of 60 runs and faster than RPCA in 44 of 60 runs. These timings refer to offline batch processing on this platform.

\subsection{Validation under time-varying drift}
\label{sec:time_varying}

\begin{figure}[!htbp]
\centering
\includegraphics[width=\columnwidth]{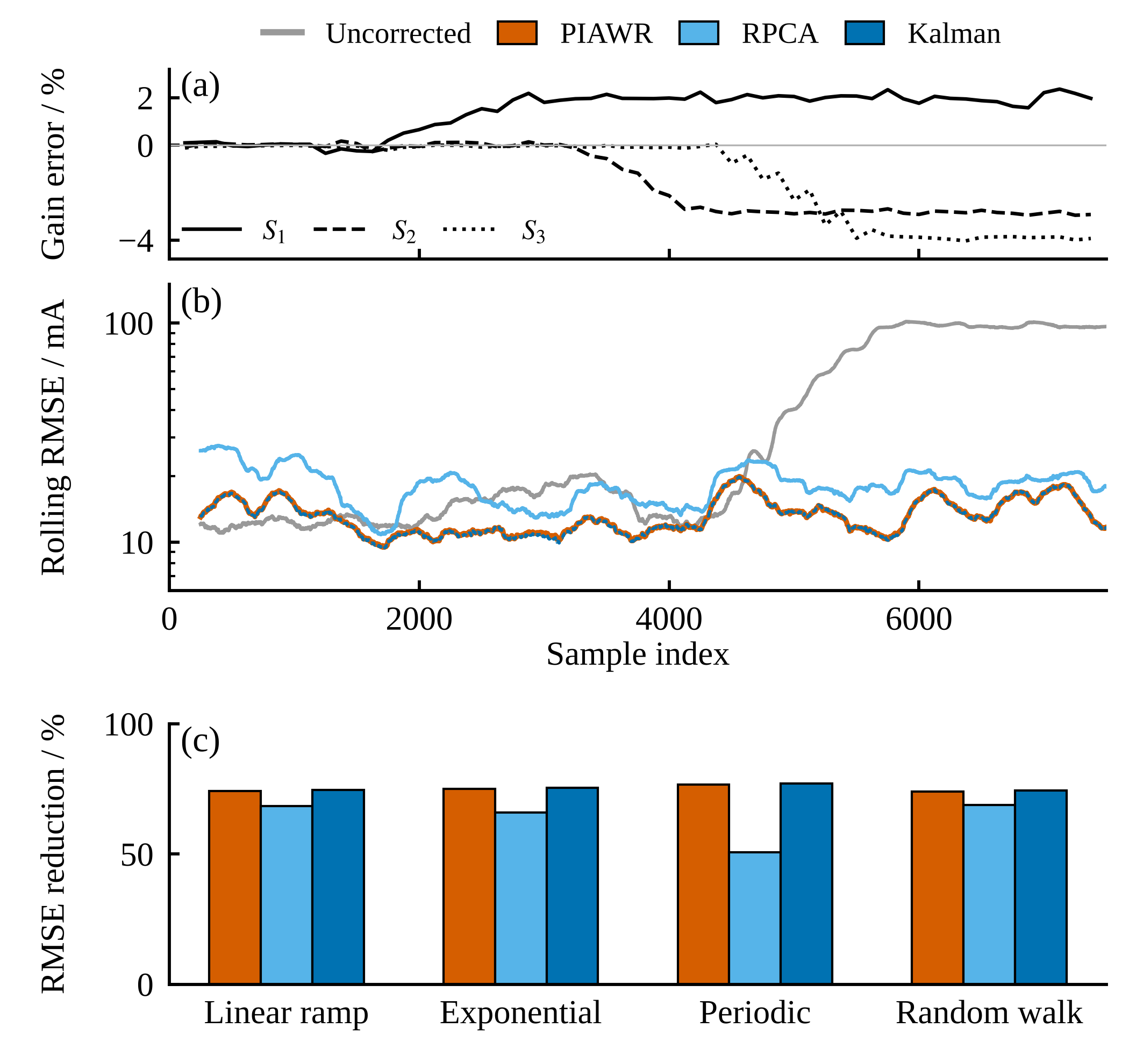}
\caption{Validation under time-varying drift on the decaying-sine record. (a) Gain error of $S_1$--$S_3$ estimated in 250-sample windows, showing drift that develops during the measurement with staggered onsets. (b) 250-sample rolling RMSE of the estimated current for the measured record; the Kalman curve (dashed) almost coincides with the PIAWR curve. (c) RMSE reduction when continuous gain drift with four temporal profiles is additionally applied to $S_6$. All methods use healthy-channel estimation only; the reference current is used only for evaluation.}
\label{fig:time_varying}
\end{figure}

To address drift whose magnitude changes with time, an additional measured record (decaying-sine excitation, 10$\times$ down-sampled, samples 1--7500) was examined. In this record, the gains of $S_1$, $S_2$ and $S_3$ remained within $\pm0.1\%$ of their calibrated values at the beginning, and then changed during the measurement with staggered onsets near samples 1600, 3500 and 4500, reaching approximately $+2\%$, $-3\%$ and $-4\%$, respectively; $S_3$ was additionally accompanied by an offset change of about $-89$\,mV (Fig.~\ref{fig:time_varying}(a)). As the drift developed, the rolling current RMSE without correction increased from about 12\,mA to about 97\,mA, whereas the PIAWR error remained between about 10 and 20\,mA over the entire record (Fig.~\ref{fig:time_varying}(b)). Over the whole record, the current RMSE was 54.99\,mA without correction, 13.44\,mA for PIAWR, 13.39\,mA for Kalman self-calibration and 18.70\,mA for RPCA, corresponding to RMSE reductions of 75.6\%, 75.7\% and 66.0\%.

To examine continuously varying drift under controlled conditions, gain drift was further applied to $S_6$, which is healthy in this record, as $u'_6(t)=b_6+[1+g(t)][u_6(t)-b_6]$ with four profiles: a linear ramp from 0 to 5\%, an exponential approach to 5\% with a time constant of 2000 samples, a periodic variation of $\pm3\%$ with a period of 2500 samples, and a random walk normalized to a maximum of 5\%. In all cases, $S_6$ was identified as drifted. The PIAWR RMSE was 13.40\,mA for every profile, compared with 13.20\,mA for Kalman self-calibration and 16.1--28.5\,mA for RPCA (Fig.~\ref{fig:time_varying}(c)). The PIAWR result was also unchanged when the ramp amplitude was varied from 1\% to 20\% and across ten random-walk realizations. This invariance follows from the reconstruction structure: once a channel is identified as drifted, its output is reconstructed from the healthy channels, so the temporal shape and magnitude of its drift do not enter the reconstructed value. The same property holds for local SPE minimization (13.41\,mA), and it is therefore a property of spatial reconstruction rather than of the adaptive weighting. The same holds for the phase of an identified channel (Section~\ref{sec:phase_drift}).

The above results use whole-record identification. To approximate online operation, identification was also repeated in sliding windows of 500 samples with a step of 250 samples, using only the samples within each window. With this windowed procedure, the PIAWR RMSE on the measured record was 13.12\,mA. When a ramp drift was applied to $S_6$ starting at sample 3000, it was detected once its gain error reached about 0.3--0.6\%, with a delay of 250--1500 samples depending on the drift rate, and $S_6$ was not flagged before the drift onset.

Two limitations should be noted. First, in the measured record $S_8$ was flagged although its gain remained within $\pm0.1\%$; consequently, before the drift appeared, the corrected error was slightly higher than the uncorrected error (Fig.~\ref{fig:time_varying}(b)), and occasional false alarms of healthy channels were also observed in the windowed identification. Second, the measured drift was produced by conditioning-circuit adjustment and the continuous profiles were applied numerically; they represent time-varying gain and offset errors, but not thermally induced TMR degradation or long-term aging.

\subsection{Phase deviations of drifted channels}
\label{sec:phase_drift}

Phase deviations were measured against the zero-flux reference. For a window spanning an integer number of fundamental periods, let $Q_k$ and $I$ be the fundamental phasors of the calibrated channel current $q_k(t)=[u_k(t)-b_k]/\xi_k$ and of the reference current. The channel phase deviation is $\Delta\varphi_k=\arg(Q_k/I)$, and the phase error of a fused current is defined in the same way. The reference current is used for calibration and phase evaluation; identification and reconstruction use the calibrated array outputs, with the prior of Eq.~\eqref{eq:theoretical_value}, $\lambda=4.6$ and Eq.~\eqref{eq:corrected_current}.

\begin{figure}[!htbp]
\centering
\includegraphics[width=\columnwidth]{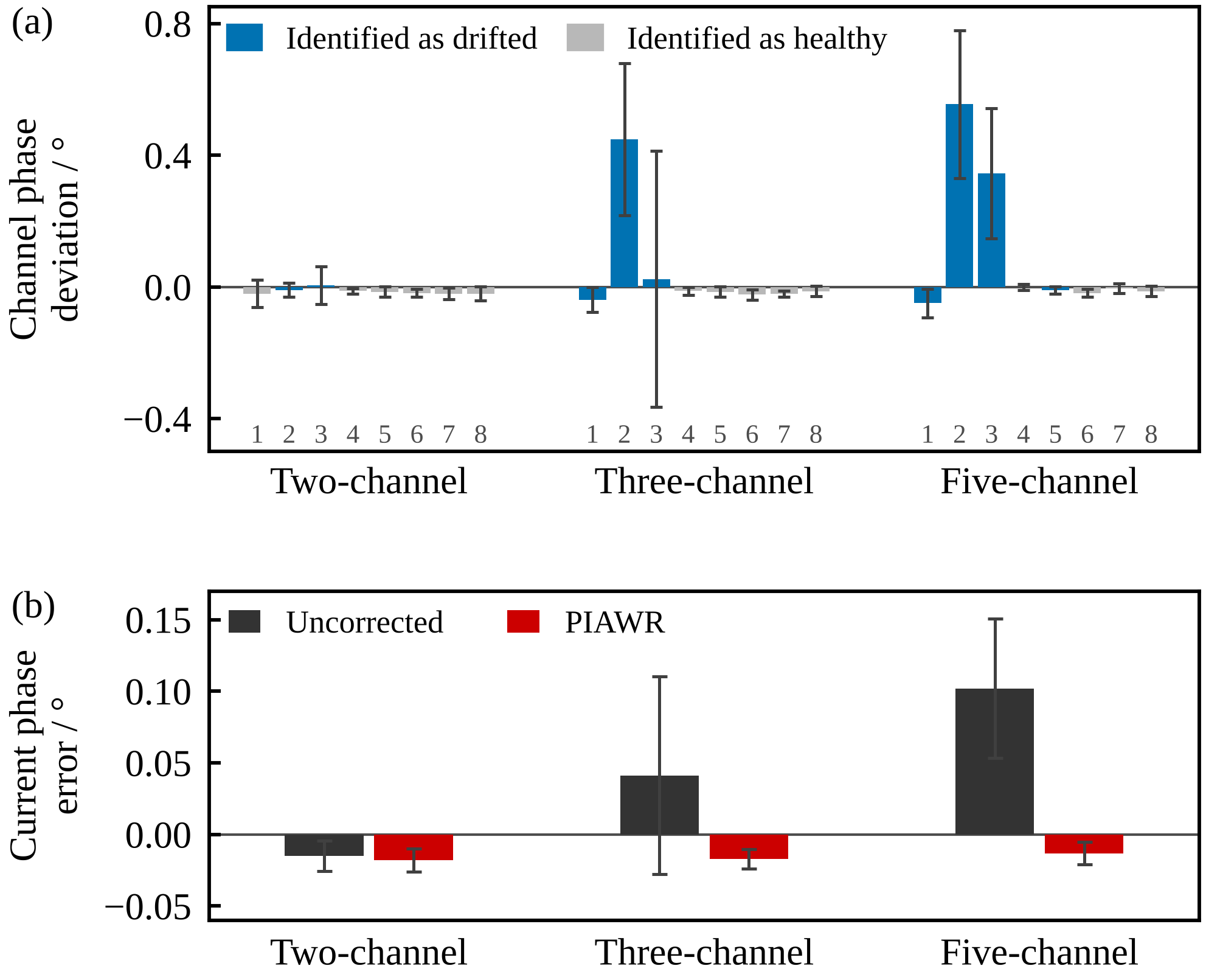}
\caption{Fundamental phase deviations in the original drift records. (a) Phase deviation of each channel; the numbers denote $S_1$--$S_8$, and blue bars mark the channels identified as drifted. (b) Phase error of the fused current without correction and with PIAWR. Bars are medians over four-period windows; error bars are standard deviations across windows.}
\label{fig:phase_original}
\end{figure}

Figure~\ref{fig:phase_original} shows the original two-, three- and five-channel drift records, evaluated in non-overlapping four-period windows (9--12 per record). No phase-offset calibration was applied to these records. The phase deviations quoted below are medians across the windows. In the two-channel record, $S_2$ and $S_3$ deviated by $-0.009^\circ$ and $0.004^\circ$, the same as the healthy channels, so this adjustment did not measurably change the phase. In the three-channel record, $S_2$ deviated by $0.45^\circ$; in the five-channel record, $S_2$ and $S_3$ deviated by $0.56^\circ$ and $0.35^\circ$, with window-to-window standard deviations of 0.2--0.4$^\circ$. The healthy-channel medians ranged from $-0.023^\circ$ to $0^\circ$, including the net channel and acquisition offsets relative to the reference. Without correction, these deviations shifted the phase of the fused current by $0.041^\circ$ and $0.102^\circ$ in the three- and five-channel records. After PIAWR, the phase errors were $-0.017^\circ$ and $-0.013^\circ$, matching the common phase offset of the healthy channels relative to the reference. Local SPE minimization gave the same values within $0.001^\circ$.

\begin{figure}[!htbp]
\centering
\includegraphics[width=\columnwidth]{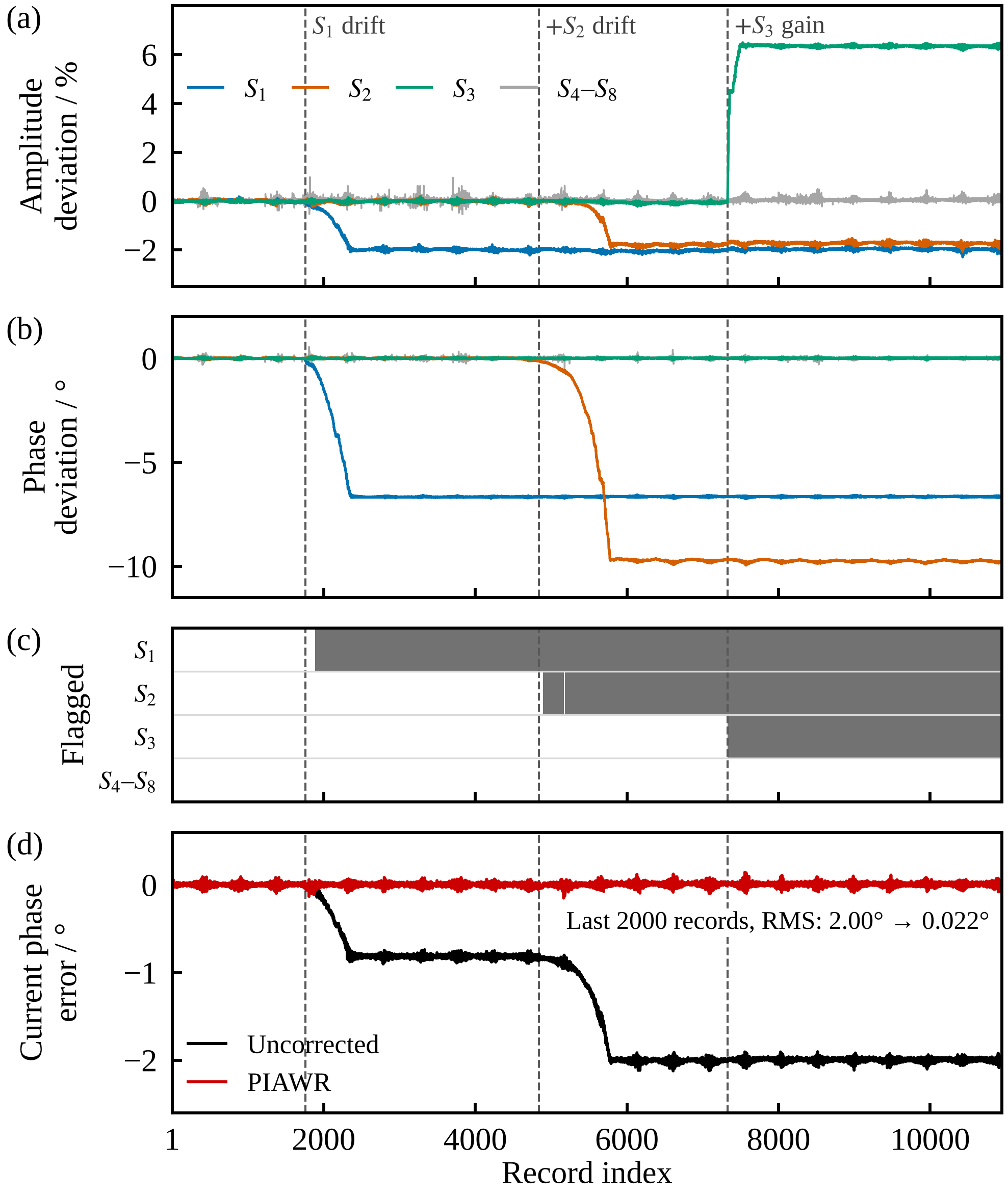}
\caption{Staged amplitude and phase drift. (a) Measured amplitude and (b) phase deviations relative to the reference current after installation calibration; dashed lines mark the drift onsets. (c) Channels flagged by sliding-window SPE identification and (d) fused-current phase error without correction and with PIAWR, evaluated on synthesized fundamental waveforms with added noise (one realization).}
\label{fig:phase_staged}
\end{figure}

These median phase deviations are below $0.6^\circ$. Larger phase drift was produced in an additional staged record, acquired with the platform and procedure of Section~\ref{sec:experiment_setup} but with a triangular current envelope; the current amplitude was swept stepwise between 2.2 and 9.8\,A. For each acquisition, the fundamental amplitude and phase of every channel and of the reference current were stored. A separate set of 200 healthy records was used for training, and the test sequence contains 10945 records, indexed from zero. Conditioning-circuit adjustments introduced drift in $S_1$, $S_2$ and $S_3$ from records 1760, 4836 and 7328, respectively (Fig.~\ref{fig:phase_staged}(a) and (b)). The corresponding stage-median amplitude and phase deviations were $-1.99\%$ and $-6.67^\circ$ for $S_1$, about $-1.8\%$ and $-9.72^\circ$ for $S_2$, and $+6.35\%$ and $0.01^\circ$ for $S_3$. For the healthy channels $S_4$--$S_8$, medians computed in blocks of approximately 500 records ranged from $-0.05\%$ to $+0.10\%$ in amplitude and from $-0.006^\circ$ to $+0.018^\circ$ in phase. Individual records had greater scatter: their 1st--99th percentile ranges were $-0.08\%$ to $+0.19\%$ and $-0.06^\circ$ to $+0.06^\circ$, respectively.

PIAWR was applied to the fundamental waveform of each record, $u_k(\theta)=A_k\sin(\theta+\varphi_k)$, reconstructed from the stored amplitude and phase and sampled at 50 points per cycle. This evaluates reconstruction at the fundamental using the measured amplitude and phase; the stored features do not retain the raw waveform or its harmonic content. Before synthesis, the fixed amplitude and phase offsets of each channel, determined against the reference current at installation, were removed; the phase offsets were $-5.6^\circ$ for $S_1$ and within $\pm0.9^\circ$ for the other channels. At the same frequency and acquisition timing, this subtraction also removes the phase contribution of any fixed interchannel sampling delay. Gaussian noise with the per-channel standard deviation $\sigma_k$ of Section~\ref{sec:detection_boundary} (1.9--2.7\,mV) was added to every training and test sample, so that the SPE limits reflect sample-level noise instead of the much smaller scatter of the averaged features. Identification used the sliding-window procedure of Section~\ref{sec:time_varying} unchanged (500-sample windows, 250-sample step and the 99\% limit of Eq.~\eqref{eq:delta_limit}). Reconstruction-error metrics are averaged over five noise realizations of the same measured amplitude and phase sequence; the realizations differed by less than $0.001^\circ$ in median phase error and 0.1\,mA in phasor error. These repeats vary the added noise and do not constitute separate hardware acquisitions.

For identification scoring, stage labels were assigned manually from the independently measured channel deviations relative to the reference current. These labels were used only to evaluate the identified sets. The stable intervals were records 0--1699 (healthy stage 0), 2500--4599 (stage 1), 5800--7319 (stage 2) and 7400--10944 (stage 3); all endpoints are inclusive. Windows began at records 0, 5, \ldots, 10935. Each contained 500 synthesized samples (10 records), giving 50\% overlap. A window was scored only if all 10 records had the same stage label; transition records 1700--2499, 4600--5799 and 7320--7399 were excluded. The four stages contributed 339, 419, 303 and 708 windows, respectively: 1769 per realization and 8845 across the five noise realizations. These overlapping windows and noise repeats of the same measured sequence are not independent experimental trials.

The identified set followed the drift stages (Fig.~\ref{fig:phase_staged}(c)) and matched the manually assigned set in 8844 of the 8845 scored windows. $S_2$ was flagged when its phase deviation was about $-0.2^\circ$ and its amplitude deviation within $\pm0.03\%$, so the SPE statistic responded to a nearly pure phase change. The single mismatch occurred in the fifth realization, in the window covering records 3875--3884: $S_6$ was flagged together with the drifted channel $S_1$. That window supplied a five-record output block, accounting for the five records with a falsely flagged healthy channel; the other four realizations had no such event. Without correction, the fused-current phase error was $-0.815^\circ$, $-2.004^\circ$ and $-1.996^\circ$ in drift stages 1--3, with fundamental phasor errors of 96.2, 232.8 and 220.6\,mA (Fig.~\ref{fig:phase_staged}(d)). With PIAWR, the median phase errors were $0.003^\circ$, $0.010^\circ$ and $0.007^\circ$ (RMS 0.019--0.024$^\circ$), and the phasor errors were 2.5, 3.2 and 3.5\,mA. Over the last 2000 records, the RMS phase error fell from $2.00^\circ$ to $0.022^\circ$. With the drifted set fixed, multiplying the $S_1$--$S_3$ phasors by $1.1\,e^{\mathrm{j}20^\circ}$ left the corrected current unchanged.

Once a drifted channel is identified, its phase no longer affects the corrected current. PIAWR does not recover that phase: the corrected current carries the phase of the healthy channels, including their common offset from the reference. Local SPE minimization gave the same phase errors, with phasor errors of 2.6, 2.9 and 4.2\,mA, so this behavior comes from spatial reconstruction rather than from the regularization or the weighting. Between drift onset and first identification, the drift entered the result, as in Section~\ref{sec:time_varying}. The staged result concerns the fundamental component; harmonic phase errors were not examined.

\subsection{Simulation under external asymmetric magnetic disturbances}
\label{sec:external_disturbance}

The response to external asymmetric magnetic disturbances was examined by a measured-data-based simulation. The healthy training record associated with the three-channel drift dataset was used as the base: its first 2000 samples formed the healthy model and the remaining samples formed the test record. Each sensor was modeled as a point sensor measuring the tangential magnetic flux density at its assigned angular position on a circle of radius $R$. Two disturbance types were added: (i) an infinitely long parallel adjacent-phase conductor at distances $D=2R$, $3R$, $5R$ and $8R$ from the array center, at azimuth $30^\circ$, carrying a current of equal amplitude to the main-conductor current with a $120^\circ$ phase shift; and (ii) a uniform external AC magnetic field with an amplitude of 1\%, 3\% or 5\% of the main-conductor field at $R$. Each case was evaluated without channel drift and with gain and offset drift in $S_2$ and $S_3$. The reference current was used only for evaluation; current predictions required by the reconstruction and self-calibration procedures were inferred from the channels selected as healthy.

\begin{figure}[!htbp]
\centering
\includegraphics[width=\columnwidth]{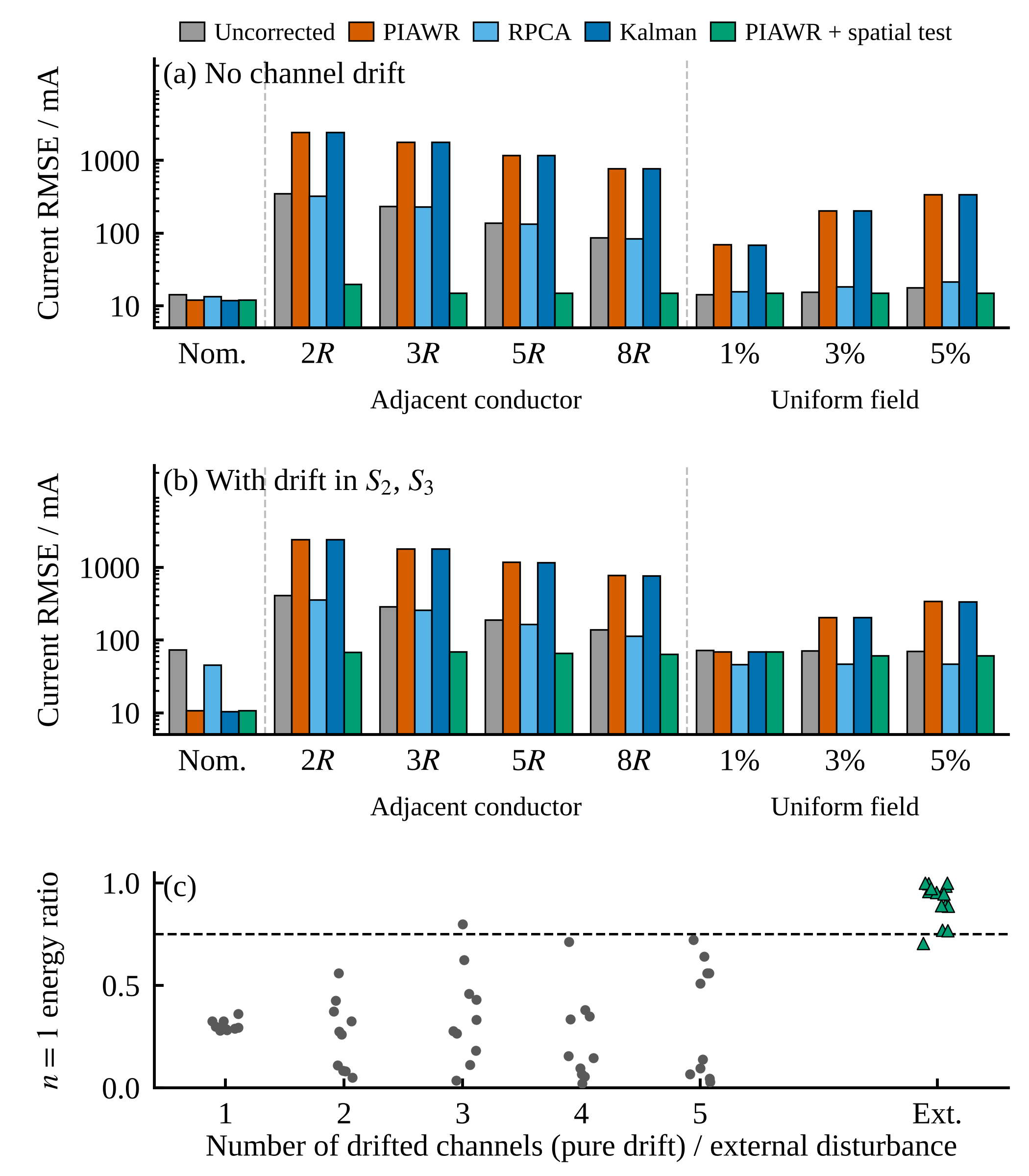}
\caption{Measured-data-based simulation under external asymmetric magnetic disturbances. (a) Current RMSE without channel drift and (b) with gain and offset drift in $S_2$ and $S_3$, for an adjacent-phase conductor at $2R$--$8R$ and a uniform external AC field of 1--5\% of the main-conductor field at $R$. ``Nom.'' denotes the corresponding case without an external disturbance. The uncorrected, PIAWR, RPCA and Kalman results use sensitivity-weighted least-squares fusion. ``PIAWR + spatial test'' suspends reconstruction, returns the uncorrected equal-weight fused current and issues an alarm when the first-spatial-harmonic test is triggered; its improvement therefore includes a change of fusion rule. (c) First-spatial-harmonic statistic $\rho_1$ for pure drift in 1--5 randomly selected channels (10 cases each) and for the external-disturbance cases; the dashed line marks the simulation-selected threshold 0.75. The reference current is used only for evaluation.}
\label{fig:external}
\end{figure}

In every disturbed case, the SPE-based identification flagged six of the eight channels, including the cases without injected channel drift. Reconstruction then amplified the current error substantially (Fig.~\ref{fig:external}(a)). For the adjacent conductor at $2R$, the current RMSE increased from 348.5\,mA without reconstruction to 2423.7\,mA with PIAWR; at $8R$, it increased from 86.6 to 774.4\,mA. For the 5\% uniform field, it increased from 17.9 to 340.2\,mA. The evaluated Kalman self-calibration implementation showed similar error amplification. Figure~\ref{fig:external}(a) and (b) also includes RPCA. In the adjacent-conductor cases without drift, its current RMSE remains close to the uncorrected sensitivity-weighted result; when drift is also present, it gives a smaller RMSE than that uncorrected baseline. In the uniform-field cases, RPCA avoids the large error amplification observed for PIAWR and Kalman, although residual error remains when drift and interference coexist.

\begin{figure*}[!t]
\centering
\includegraphics[width=0.70\textwidth]{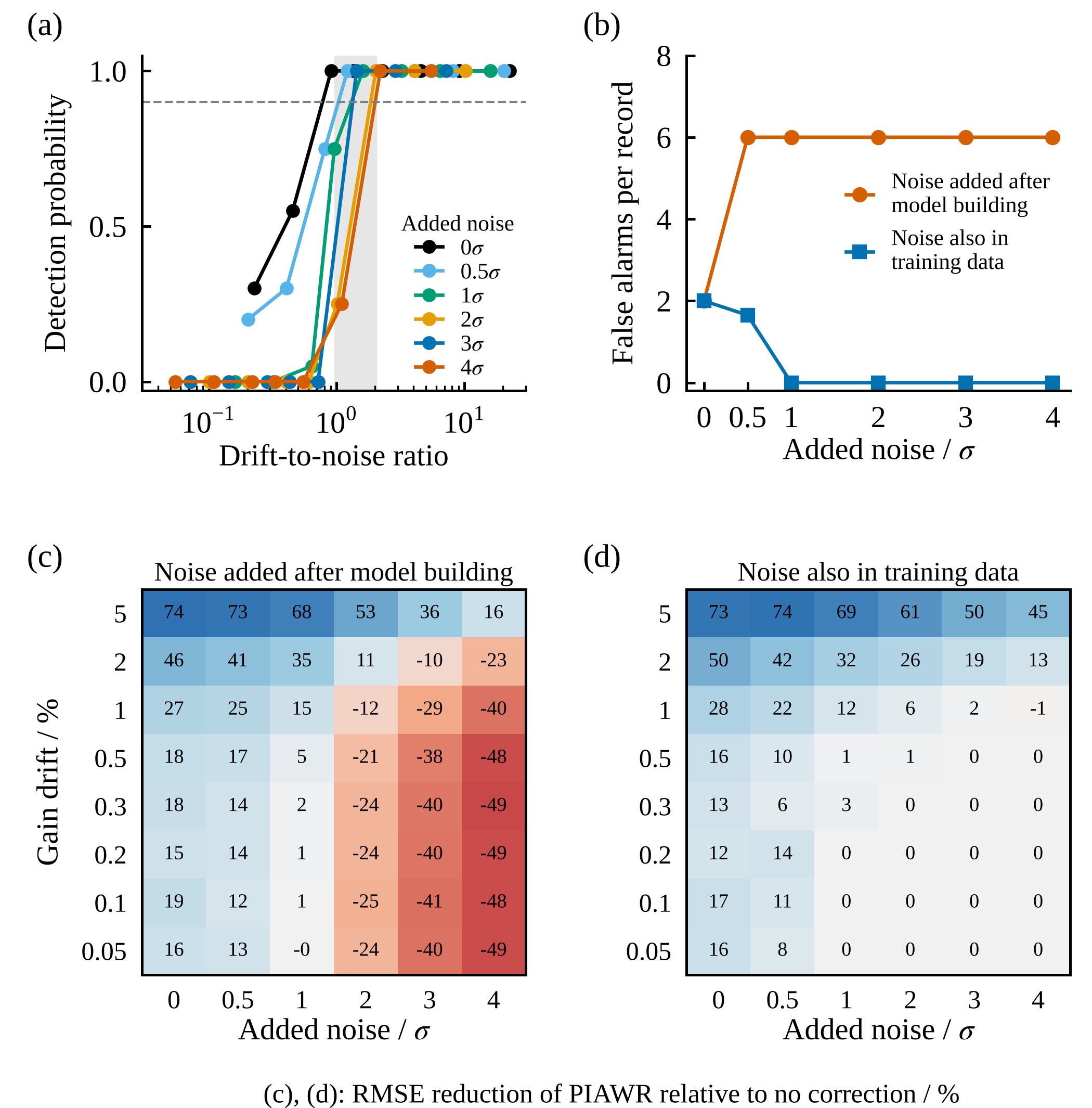}
\caption{Measured-data-based detection-boundary simulation under drift amplitude and noise level. (a) Empirical detection probability versus drift-to-noise ratio when added noise is included in both model building and testing; the shaded band marks ratios of 1--2 and the dashed line marks probability 0.9. (b) Mean number of falsely flagged channels per drift-free record. (c), (d) Mean current RMSE reduction of PIAWR relative to no correction (\%) for gain drift of 0.05--5\% and added noise of 0--$4\sigma_k$, with noise added only after model building (c) or also included during model building (d). Drift-injection conditions use 20 trials with one randomly selected abnormal channel; $\sigma_k$ is the baseline training-residual standard deviation of channel $k$. Negative reductions indicate harmful correction.}
\label{fig:detection_boundary}
\end{figure*}

The error amplification is related to the spatial cancellation of the external field. In the quasi-static model, a conductor outside the sensing circle contributes zero circulation around that circle, so the tangential disturbance field has no zeroth-order angular Fourier component. For the nominal eight-sensor array with equally spaced positions $\theta_k=\theta_0+2\pi(k-1)/8$,
\begin{equation}
\frac{1}{8}\sum_{k=1}^{8}\exp(\mathrm{i}n\theta_k)=0,
\qquad n\notin8\mathbb{Z}.
\label{eq:external_harmonic_cancellation}
\end{equation}
Thus, with ideal tangential sensing and calibration, an equal-weight average cancels angular harmonics whose orders are not multiples of eight. A uniform external field contributes only the first angular harmonic and is canceled in this ideal configuration. An external conductor also produces higher harmonics, including orders that can alias into the eight-point average; its rejection is therefore not exact in general. Sensor-position, orientation and calibration errors can further weaken this cancellation.

The fusion rule is important when interpreting Fig.~\ref{fig:external}. With uncorrected equal-weight fusion as in Eq.~\eqref{eq:corrected_current}, the RMSE remained 15.0--19.7\,mA in the disturbed cases without channel drift, compared with 15.1\,mA in the undisturbed record. The uncorrected benchmark bars instead use the sensitivity-weighted least-squares fusion in Eq.~\eqref{eq:benchmark_fusion}. In terms of per-channel current estimates, its normalized weights are proportional to $\xi_k^2$ and need not be equal, which weakens spatial cancellation; the adjacent-conductor cases then give 86.6--348.5\,mA. Reconstructing the flagged channels from selected observations under a main-conductor-only correlation model further distorts the compensating angular disturbance pattern. A low RMSE after reverting to equal-weight fusion therefore reflects preserved array cancellation.

To test for a dominant first angular harmonic, define the calibrated channel-current vector $\boldsymbol{q}(t)$ by $q_k(t)=[u_k(t)-b_k]/\xi_k$, and remove its instantaneous channel mean:
\begin{equation}
\boldsymbol{d}(t)=\left(\mathbf{I}_N-\frac{1}{N}\boldsymbol{1}\boldsymbol{1}^{\mathsf T}\right)\boldsymbol{q}(t).
\label{eq:external_spatial_deviation}
\end{equation}
Let $\mathbf{C}_{\mathrm{train}}$ and $\mathbf{C}_{\mathrm{test}}$ be the temporal covariance matrices of $\boldsymbol{d}(t)$ in the healthy training and test records, respectively, and set $\Delta\mathbf{C}=\mathbf{C}_{\mathrm{test}}-\mathbf{C}_{\mathrm{train}}$. The orthogonal projector $\mathbf{P}_1$ spans the two vectors with entries $\cos\theta_k$ and $\sin\theta_k$. The simulation statistic is
\begin{equation}
\rho_1=\frac{\mathrm{tr}(\mathbf{P}_1\Delta\mathbf{C}\mathbf{P}_1)}{\mathrm{tr}(\Delta\mathbf{C})}.
\label{eq:external_rho1}
\end{equation}
It is evaluated for the safeguard only when $\mathrm{tr}(\Delta\mathbf{C})>E_{\mathrm{noise}}>0$, where $E_{\mathrm{noise}}$ is the noise-energy baseline estimated from the healthy training record. This gate ensures a positive denominator. A covariance difference need not be positive semidefinite, so $\rho_1$ is an empirical excess-covariance statistic and is not automatically bounded between zero and one in arbitrary records. The values in Fig.~\ref{fig:external}(c) describe the present simulation.

The statistic averaged 0.30 for single-channel drift and ranged from 0.02 to 0.80 for two- to five-channel drift, while the external-disturbance cases gave 0.77--1.00. With the excess-energy condition above and $\rho_1>0.75$, reconstruction was suspended and the uncorrected equal-weight fused current was returned together with an alarm. Without channel drift, the disturbance-case RMSE then returned to 15.0--19.7\,mA. With simultaneous drift, it was 61--70\,mA (Fig.~\ref{fig:external}(b)): the drift remained uncorrected, but the approximately 200--2400\,mA reconstruction-induced errors were avoided. One of the 50 pure-drift cases, a three-channel case with $\rho_1=0.80$, triggered the safeguard.

The first harmonic is dominant for the tested external fields, but its spatial structure is not unique to an external source: multichannel drift can also have a substantial projection onto that subspace. The test is therefore a reconstruction safeguard for this simulation, not a physical diagnosis of the disturbance. Its threshold was selected from the present cases, and the observed drift and disturbance ranges overlap. The results show that SPE identification alone cannot reliably distinguish the tested external fields from channel drift, and that preserving the uncorrected spatial average can prevent severe error amplification. They do not establish simultaneous drift-and-disturbance correction. The point-sensor, purely tangential and infinite-parallel-conductor assumptions, together with the change of fusion rule, limit the scope of the result. Independent disturbance directions, amplitudes and drift patterns, followed by experiments with a real adjacent conductor, are required to validate the safeguard and its threshold.

\subsection{Detection boundary under drift amplitude and noise}
\label{sec:detection_boundary}

The drift-amplitude and noise boundary was examined using the healthy record associated with the three-channel dataset. The first 2000 samples formed the model-building segment and the remaining 3500 samples formed the test segment. In each drift-injection trial, one channel was selected at random and given either a constant gain drift of 0.05--5\% with a random sign, or an offset drift of 0.5--10\,mV. Independent Gaussian noise was added at levels of 0, 0.5, 1, 2, 3 and 4 times each channel's baseline training-residual standard deviation $\sigma_k$. The baseline values were 1.9--2.7\,mV, corresponding to approximately 14--23\,mA after channel calibration. Two protocols were compared: added noise in the test segment only, representing a noise increase after model building; and added noise at the same level in both the model-building and test segments, representing noise conditions incorporated into the healthy model and SPE control limits. Each condition used 20 trials. Separate drift-free trials assessed false alarms.

Detection probability is the fraction of trials in which the injected abnormal channel is flagged. It does not require that every other channel be classified correctly. Figure~\ref{fig:detection_boundary}(b) separately reports the mean number of healthy channels falsely flagged per drift-free record, rather than a per-sample false-alarm probability. The drift-to-noise ratio in Fig.~\ref{fig:detection_boundary}(a) compares the drift-induced channel-output change with the total channel noise standard deviation. Here, $\sigma_k$ denotes the baseline residual scale; the horizontal-axis multiplier denotes the added noise, not the total noise.

When the added noise was also included during model building, the empirical detection curves approximately aligned with the drift-to-noise ratio (Fig.~\ref{fig:detection_boundary}(a)). Across the tested noise levels, the transition to detection probability above 0.9 occurred at ratios of approximately 1--2. The corresponding gain-drift levels were approximately 0.2\%, 0.5\%, 1\% and 2\% for added noise of 0, $1\sigma_k$, $2$--$3\sigma_k$ and $4\sigma_k$, respectively. Small undetected drifts generally yielded little or no reconstruction benefit, with mean RMSE reduction approaching zero in Fig.~\ref{fig:detection_boundary}(d). Under matched noise, the displayed 1\% drift, $4\sigma_k$ case still gave a small negative reduction of approximately $-1$\%. No false alarms were observed in the 20 drift-free trials at added noise levels of $1\sigma_k$ or greater.

When noise increased only after model building, the SPE limits derived from the cleaner segment became over-sensitive to healthy-channel fluctuations. At $0.5\sigma_k$ added noise, approximately six healthy channels were flagged per drift-free record (Fig.~\ref{fig:detection_boundary}(b)), leaving approximately two channels classified as healthy without establishing that the reference pair was reliable. At added noise of $2\sigma_k$ or greater, the displayed gain drifts up to 1\% gave negative RMSE reductions of approximately $-12$\% to $-49$\% (Fig.~\ref{fig:detection_boundary}(c)). A 2\% gain drift retained an approximately 11\% reduction at $2\sigma_k$, but gave reductions of approximately $-10$\% and $-23$\% at $3\sigma_k$ and $4\sigma_k$. The 5\% gain drift retained positive reductions at all tested noise levels. The separately evaluated offset-drift cases showed the same qualitative sensitivity to noise mismatch, with a detection transition of approximately 2--5\,mV, of order one to two times the baseline residual scale; the offset results are not plotted in Fig.~\ref{fig:detection_boundary}.

Even without added noise, approximately two channels were falsely flagged per drift-free record. This is consistent with imperfect agreement between the model-building and test segments of the base record and shows that a nominal 99\% SPE control limit does not ensure the intended record-level specificity. An injected channel can be detected while the remaining reference set is incorrectly selected; detection probability, false alarms and corrected-current error must therefore be assessed together.

These results quantify a conditional operating boundary for single-channel gain and offset drift on the tested record. When the noise conditions are represented in the healthy model, detection improves once the drift-induced output change is of order one to two times the total channel noise standard deviation. A noise increase after model building can instead trigger widespread false alarms and harmful reconstruction. Monitoring the noise level and checking the validity of the SPE limits are consequently important before reconstruction; renewed healthy-data calibration or validated noise-adaptive limits are possible responses.

\FloatBarrier
\section{Conclusion}
This work presented PIAWR for correcting time-domain measurement errors in magnetic-array current sensors. The method combines combinatorial PCA--SPE identification, reconstruction from selected healthy channels, calibration-based regularization, and Huber-rule adaptive weighting. The calibration term introduces previously obtained voltage--current information while using the same healthy observations as the residual term; it is not an independent current measurement. The fixed regularization parameter is selected offline, and its applicability depends on retaining a valid calibration and reliable reference channels.

The measured two-, three-, and five-channel drift records demonstrate correction under the tested conditions, including a five-channel case with three remaining healthy channels. The channel-count stress test shows that two healthy channels are a necessary structural minimum for the reference-pair scheme, but are insufficient to guarantee correct identification or beneficial reconstruction. All-channel drift lies outside the supported assumptions. The ablation results attribute the principal observed improvement to calibration regularization. Huber weighting has little effect with clean reference channels, but it reduces the error when a channel treated as healthy is contaminated; this protection is strongest without the physical prior (6.4--19.6\%), small at the selected $\lambda$ (1--3\%), and requires more than three reference channels.

PIAWR and the evaluated Kalman self-calibration implementation perform comparably on the original drift datasets. In the additional semi-synthetic experiment with Gaussian noise in an already identified abnormal channel, PIAWR has a lower time-domain current RMSE than the fixed-parameter Kalman implementation: 14.604\,mA versus 17.357\,mA. The advantage comes from excluding the noisy target from the healthy reference set.

The additional decaying-sine record validates correction of gain and offset errors that develop during measurement. PIAWR reduces the whole-record current RMSE from 54.99\,mA to 13.44\,mA, comparable to Kalman self-calibration at 13.39\,mA. Controlled continuous-drift profiles and sliding-window identification further examine temporal variation and detection delay. False alarms and the number of reliable healthy channels limit this correction.

PIAWR replaces the samples of identified channels and does not estimate their phase. Phase deviations measured against the reference current reached 0.56$^\circ$ in drifted channels of the original records and $-9.7^\circ$ in an additional staged record. After identification and reconstruction, these phase errors no longer appeared in the corrected current; in the staged record, the RMS phase error of the fused current fell from 2.00$^\circ$ to 0.022$^\circ$. The staged result concerns the fundamental component. Frequency-domain and harmonic-specific phase compensation are outside the scope of the method.

The external-field simulation exposes a separate failure mode: SPE identification can interpret spatially smooth interference as channel drift and reconstruction can amplify the current error. A simulation-selected first-spatial-harmonic safeguard avoids this amplification by suspending reconstruction and returning the uncorrected equal-weight spatial average. The result depends on the array geometry and fusion rule; simultaneous channel drift remains uncorrected.

The amplitude--noise scan quantifies a separate detection boundary for single-channel drift. Under the tested matched-noise conditions, detection probability exceeds 0.9 at drift-to-noise ratios of approximately 1--2. When noise increases after model building, widespread false alarms can reduce the reliable reference set and cause harmful correction. The healthy-model and SPE-limit validity must therefore be checked alongside the magnitude of the detected drift.

Controlled conditioning-circuit adjustments and added channel noise do not establish month-scale TMR stability. Long-duration aging and temperature cycling, detection-limit validation across independent records and multichannel faults, experimental external-field validation, phase-drift validation at harmonic frequencies, and installation-geometry changes require further dedicated study.

\section*{Declaration of generative AI and AI-assisted technologies in the manuscript preparation process}
Generative AI was used for language polishing. The authors reviewed the content and take full responsibility for the article.

\bibliographystyle{elsarticle-num}

\bibliography{Bibliography}

\end{document}